\documentclass[trackchanges]{aastex701}

\usepackage{subcaption}  
\usepackage{float}
\usepackage{booktabs}
\begin{document}

\title{Multi-point Observations of Ion-Kinetic Fluctuations and Anisotropies in the Turbulent Solar Wind}

\author[orcid=0009-0006-6493-5851,sname='Angeles']{Alvin J. G. Angeles}
\altaffiliation{}
\affiliation{Department of Physics and Astronomy and Institute for the Study of Earth, Oceans, and Space, University
of New Hampshire, Durham, NH 03824, USA}
\email[show]{alvin.angeles@unh.edu}  
\correspondingauthor{Alvin J. G. Angeles}

\author[orcid=0000-0002-2526-2205, sname='Spence']{Harlan E. Spence} 
\altaffiliation{Southwest Research Institute , San Antonio, TX 78238, USA}
\affiliation{Department of Physics and Astronomy and Institute for the Study of Earth, Oceans, and Space, University
of New Hampshire, Durham, NH 03824, USA}
\email{harlan.spence@unh.edu}

\author[orcid=0000-0002-5379-1542,sname='Smith']{Charles W. Smith}
\affiliation{Department of Physics and Astronomy and Institute for the Study of Earth, Oceans, and Space, University
of New Hampshire, Durham, NH 03824, USA}
\email{charles.smith@unh.edu}

\author[orcid=0000-0001-8593-7289, sname='Vasquez']{Bernard J. Vasquez}
\affiliation{Department of Physics and Astronomy and Institute for the Study of Earth, Oceans, and Space, University of New Hampshire, Durham, NH 03824, USA}
\email{bernie.vasquez@unh.edu}

\author[orcid=0000-0002-9163-6009,sname='Cohen']{Ian J. Cohen}
\affiliation{Applied Physics Laboratory, John Hopkins University, Laurel, Maryland 20723, USA}
\email{ian.cohen@jhuapl.edu}

\author[orcid=0000-0003-1304-4769,sname='Gershman']{Daniel J. Gershman}
\affiliation{NASA Goddard Space Flight Center, Greenbelt, MD 20771, USA}
\email{daniel.j.gershman@nasa.gov}

\author[orcid=0000-0002-8574-0416,sname='Wei']{Hanying Wei}
\affiliation{Department of Earth, Planetary, and Space Sciences, University of California Los Angeles,
Los Angeles CA 90095-1567}
\email{hwei@igpp.ucla.edu}

\author[orcid=0000-0001-6890-2973,sname='Genestreti']{Kevin J. Genestreti}
\altaffiliation{Southwest Research Institute , San Antonio, TX 78238, USA}
\affiliation{Department of Physics and Astronomy and Institute for the Study of Earth, Oceans, and Space, University of New Hampshire, Durham, NH 03824, USA}
\email{kevin.genestreti@swri.org}

\author[orcid=0000-0001-6905-2288,sname='Gabrielse']{Christine Gabrielse}
\affiliation{The Aerospace Corporation, 14745 Lee Road, Chantilly, VA, 20151, USA}
\email{christine.gabrielse@aero.org}

\author[orcid=0000-0002-8435-7220,sname='Fischer']{David Fischer}
\affiliation{Space Research Institute, Austrian Academy of Science, Doktor-Ignaz-Seipel-Platz 2, 1010 Wien, Austria}
\email{David.Fischer@oeaw.ac.at}

\author[orcid=0000-0003-0086-6288,sname='Magnes']{Werner Magnes}
\affiliation{Space Research Institute, Austrian Academy of Science, Doktor-Ignaz-Seipel-Platz 2, 1010 Wien, Austria}
\email{Werner.Magnes@oeaw.ac.at}

\author[orcid=0000-0003-0452-8403,sname='Burch']{James L. Burch}
\affiliation{Southwest Research Institute , San Antonio, TX 78238, USA}
\email{jim.burch@swri.org}

\author[orcid=0000-0001-7188-8690,sname='Torbert']{Roy B. Torbert}
\affiliation{Department of Physics and Astronomy and Institute for the Study of Earth, Oceans, and Space, University of New Hampshire, Durham, NH 03824, USA}
\email{Roy.Torbert@unh.edu}

%\collaboration{all}{The Terra Mater collaboration}

\begin{abstract}

Utilizing a modified two-point cross-correlation analysis and high-resolution multi-spacecraft data from the Magnetospheric Multiscale Mission (MMS), we are able to characterize the behavior of ion-kinetic scale magnetic turbulent fluctuations in the solar wind. Our findings indicate that ion-kinetic turbulent structures are dominated by highly anisotropic quasi-two-dimensional (2D) turbulence. We find that the trace magnetic correlation depends on the orientation of the spacecraft relative to the mean field; correlations are highest parallel to the mean field ($\sim0.9$) out to the largest spacecraft separations ($\sim250 \ \text{km}$), and decrease ($\sim0.7$) perpendicular to the field over the same range. 
The decomposition of the fluctuations into compressive (field-aligned) and transverse components relative to the local mean magnetic field showed that transverse fluctuations are more strongly correlated than compressive ones. The transverse fluctuations are themselves anisotropic within the plane perpendicular to the local magnetic field, with the cross-flow component being more strongly correlated than the flow-projected one.
These findings demonstrate that the anisotropic, quasi-2D dominated nature of solar wind turbulence extends into the ion-kinetic regime, despite dissipation dynamics, with transverse and compressive field components exhibiting distinct anisotropic geometries.

\end{abstract}



\section{Introduction} 

Turbulence in the solar wind is a ubiquitous and multiscale phenomenon in the heliosphere. It is a dynamic, cascading process where distinct characteristics manifest depending on scale size. Turbulence at the largest scales exhibits a $1/f$ scaling behavior \citep{matthaeusLowFrequency$frac1f$Noise1986a,nicolQUANTIFYINGANISOTROPYSOLAR2009}. At the outer scale, where the cascade transitions between the energy containing and inertial ranges, magnetic fluctuations display isotropic behavior \citep{wicksPowerSpectralIndex2010}. As turbulence cascades further into the inertial scale, the isotropic nature gives way to a quasi-two-dimensional (2D) state induced by the presence of local mean magnetic fields \citep{matthaeusEvidencePresenceQuasitwodimensional1990}. When the cascade approaches ion-kinetic scales, the magnetic power spectrum steepens. This marks a transition from large scale MHD turbulence to a kinetic regime that has often been described as Kinetic Alfvén Waves (KAWs). Whether turbulent anisotropies at kinetic scales still retain  slab/2D behavior \citep{Bieber1996} as seen at MHD scales remains an open observational question.

Turbulent anisotropies have been measured by single spacecraft measurements, \citep{angelesCorrelationFunctionMagnetic2025a,dassoAnisotropyFastSlow2005,Hamilton2008,horburyAnisotropicScalingMagnetohydrodynamic2008,matthaeusEvidencePresenceQuasitwodimensional1990,saksheeMHDscaleAnisotropySolar2022} and increasingly, by multi-spacecraft observations \citep{chasapisScalingAnisotropySolar2020,heTwodimensionalCorrelationFunctions2011,huangMultiSpacecraftMeasurementAnisotropic2021,osmanMultispacecraftMeasurementAnisotropic2006,osmanMultispacecraftMeasurementAnisotropic2009}. These missions have relied on a myriad of analysis techniques, including the two point cross-correlation between spacecraft that we employ in this study \citep{chasapisScalingAnisotropySolar2020,matthaeusSpatialCorrelationSolarWind2005}. Using high resolution data from the Magnetospheric Multiscale Mission (MMS) coupled with a modified two point cross-correlation analysis of the local mean magnetic field, we are able to characterize ion-kinetic scale turbulent fluctuations. We find that the trace and mean-field-aligned component fluctuations exhibit a highly anisotropic, quasi-2D dominated structure, with the transverse components showing longer correlation lengths than the compressive component. These results extend previously established inertial range anisotropy signatures into ion-kinetic scales.

In Section 2, we describe instrumentation, data selection, and analysis techniques used in this study. Section 3 presents the cross-correlation analysis of the fluctuations for both the correlation trace and the mean-field-aligned components. Section 4 discusses our results, and summarizes our findings.

%% The "ht!" tells LaTeX to put the figure "here" first, at the "top" next
%% and to override the normal way of calculating a float position.
%% The asterisk after "figure" tells the compiler to span multiple columns
%% if a two column style is selected.
%\begin{figure*}[ht!]
%\plotone{AuthorChargeInfographic.png}
%\caption{The AAS journals are operated as a nonprofit venture, and author charges fairly recapture costs for the services provided in the publishing process. The chart above breaks down the services that author charges go toward. The AAS Journals' Business Model is outlined in a \href{https://aas.org/posts/news/2023/08/aas-open-access-publishing-model-open-transparent-and-fair}{2023 post}.
%\label{fig:general}}
%\end{figure*}

\section{Methods} \label{sec:methods}
We utilized data from the MMS spacecraft constellation (MMS 1-4) \citep{burchMagnetosphericMultiscaleOverview2016a} taken during the 2019 solar wind turbulence campaign. Using a modified correlation analysis technique based on short analysis intervals of the local magnetic field \citep{angelesCorrelationFunctionMagnetic2025a}, together with a direct two-point cross-correlation of the local magnetic field fluctuations between spacecraft pairs \citep{chasapisScalingAnisotropySolar2020,bandyopadhyayDirectMeasurementSolarwind2020,matthaeusSpatialCorrelationSolarWind2005} we are able to probe wavevector anisotropies at ion-kinetic scales in the solar wind.

\subsection{Instruments}
MMS is uniquely positioned for a study of this nature. Its four spacecraft each contain a suite of identical instruments  that provide us with the high-resolution data required to probe into the dissipation scale. In addition, the average spacecraft separation distances during the 2019 solar wind turbulence campaign are on the order of tens to hundreds of kilometers, making MMS ideal to probe into small-scales.

We utilized several instruments onboard MMS. The primary instrument used in this analysis was the Fluxgate magnetometer (FGM), which has a fast survey resolution of 16 samples/second \citep{russellMagnetosphericMultiscaleMagnetometers2016a,torbertFIELDSInstrumentSuite2016a} in regions of interest (ROI). Secondary instruments included the Fast Plasma Investigation (FPI) instrument \citep{pollockFastPlasmaInvestigation2016a} (fast survey mode, 1 sample every 4.5 seconds \citep{Gershman_Giles_Pollock_Moore_Burch_2022}), the Magnetic Ephemeris Coordinates (MEC) \citep{tooleyMagnetosphericMultiscaleConstellation2016a} system, and the Energetic Ion Spectrometer (EIS) of the Energetic Particle Detector (EPD) suite \citep{maukEnergeticParticleDetector2016a}. The FPI and the MEC were leveraged to assess local plasma conditions (bulk ion velocity and ion density) and the orbital trajectory of the MMS constellation, respectively while the EIS was used to monitor the presence of energetic particles.

\subsection{Data}
The goal of this study is to characterize the anisotropic behavior of turbulent fluctuations in the ion-kinetic dissipation range of the solar wind using multi-point cross-correlations. To this end, we selected an analysis window during the MMS solar wind turbulence campaign, which ran through February of 2019. During this unique timeframe, the MMS spacecraft were arranged in a string-of-pearls configuration as opposed to its nominal tetrahedral positioning. Spacecraft pair separations ranged from 10's to 100's of km. In addition, the spacecraft spent a prolonged duration in the pristine solar wind upstream of Earth's bow shock.

We identified a 9 hr 56 min interval spanning 01:52 UTC to 11:48 UTC on February 21, 2019 which extends the interval used in \cite{angelesCorrelationFunctionMagnetic2025a} by approximately 2 hours. During this period, MMS was in a ROI and was collecting FGM data in fast survey mode (16 $Hz$ as opposed to slow survey mode 8 $Hz$ outside the ROI \citep{Russell_2022}). The magnetic field timeseries is shown in Figure 1a and its associated power spectrum averaged across all four spacecraft is shown in Figure 1b. MMS was approximately 28.3 $R_{E}$ at the apoapsis of its orbit during this time. MMS FPI measurements are known to carry certain biases in the solar wind, so we provide a comparison with OMNI data \citep{robertsStudySolarWind2021a}. The average characteristic plasma parameters observed by MMS and OMNI for this interval can be seen in Table 1. The values shown in Table 1 are typical of those found in the solar wind at 1 AU \citep{kleinSolarWindPlasma2019,verscharenMultiscaleNatureSolar2019}. Because the interval is representative in its bulk conditions, we expect our anisotropy findings to extend to comparable solar wind intervals, though further studies are needed to establish this statistically. 

During this interval \cite{angelesCorrelationFunctionMagnetic2025a} identified two periods of time (09:45-10:00, 10:30-10:50 UTC) using the MMS-1 EIS where the spacecraft may have been magnetically connected to the bow shock. To further investigate the presence of energetic particles in this study, we examined the EIS energy by-time of flight (ExTOF) and pitch angle distributions (PAD) across the entire time period. MMS-1 was the only spacecraft in the constellation that took EIS data during the duration of this study. Due to the close separations between the MMS spacecraft, we can assume that the particle readings of MMS-1 are representative of the other probes. In addition to the two periods noted in the prior study, a third instance of energetic particles was detected from 03:20 - 03:52 UTC (Figure 2). During this interval, the magnetic field exhibits wave activity, potentially indicating the spacecraft being connected to the bow shock (Figure 2b). Because this study focuses on observing turbulence in the solar wind, we have excluded these intervals where the spacecraft were magnetically connected to the bow shock. These periods are short in duration relative to the full analysis (201 out of 1788, 20-second intervals, $\sim11\%$). All data were taken from the MMS Science Data Center.

\begin{figure}[h]
\centering
\begin{subfigure}{0.48\textwidth}
    \includegraphics[width=\textwidth]{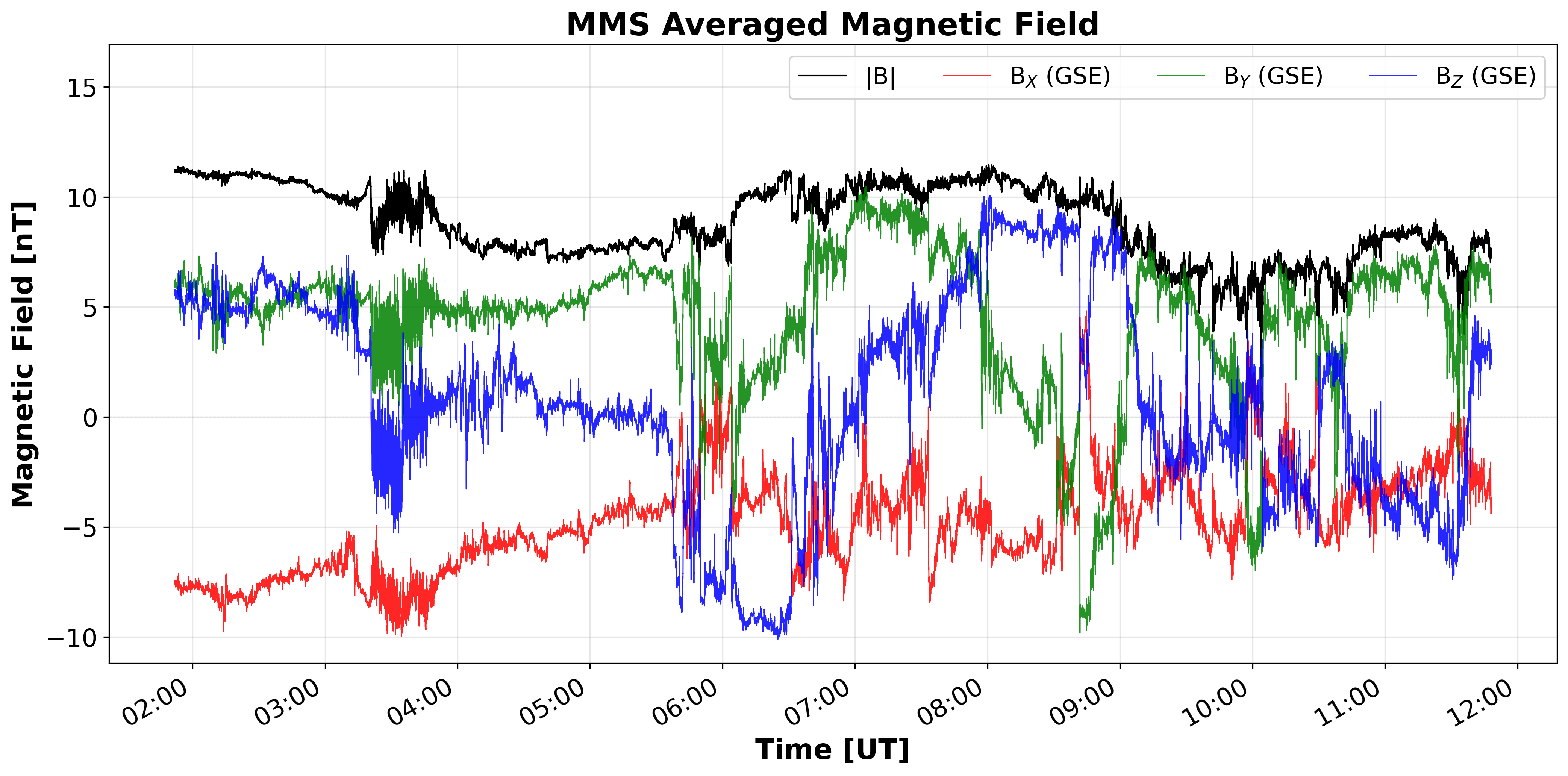}
    \caption{}
    \label{fig:panela}
\end{subfigure}
\hfill
\begin{subfigure}{0.48\textwidth}
    \includegraphics[width=\textwidth]{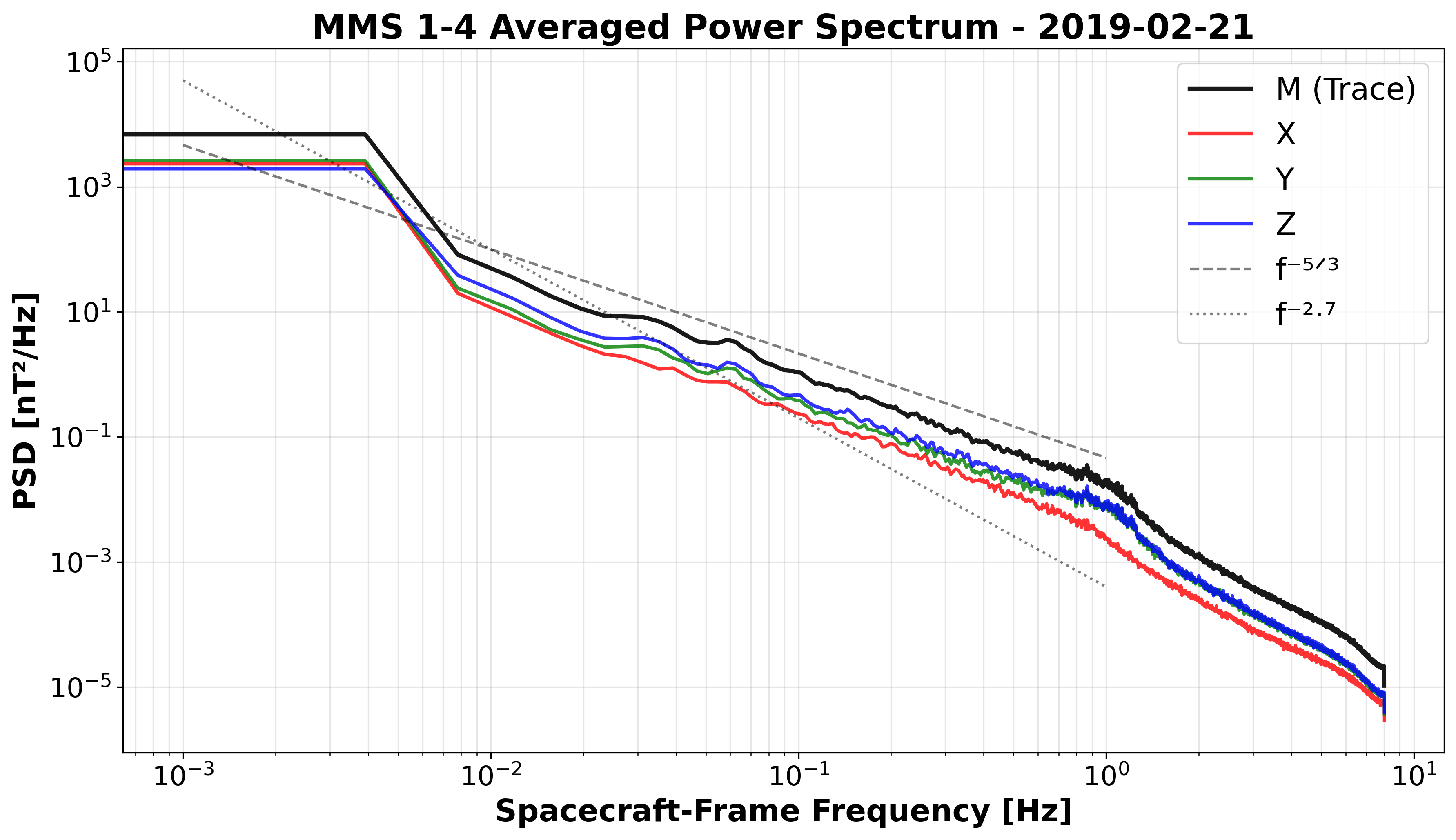}
    \caption{}
    \label{fig:panelb}
\end{subfigure}
\caption{1a: Magnetic field timeseries in GSE coordinates averaged across all four MMS spacecraft for the 9 hr 56 min interval on February 21, 2019 from 01:52-11:48 UTC. $B_{Mag}$ is denoted by the black line, $B_{X_{GSE}}$ is the red line, $B_{Y_{GSE}}$ is the green line, and $B_{Z_{GSE}}$ is the blue line. 1b: Magnetic power spectral density computed for each spacecraft and averaged over MMS 1-4. The trace is denoted by the black line, $X_{GSE}$ is shown in red, $Y_{GSE}$ in green, and $Z_{GSE}$ by the blue line. Dashed and dotted lines are reference power laws $f^{-5/3}$ (Kolmogorov inertial range) and $f^{-2.7}$ (kinetic range steepening). The rollover occurring in the spectra around 6 Hz is due to the filter onboard the FGM and may distort observations out to $\sim$ 66 km.} 
\label{fig:combined}
\end{figure}

\begin{figure}[h]
    \centering
    \includegraphics[width=0.75\linewidth]{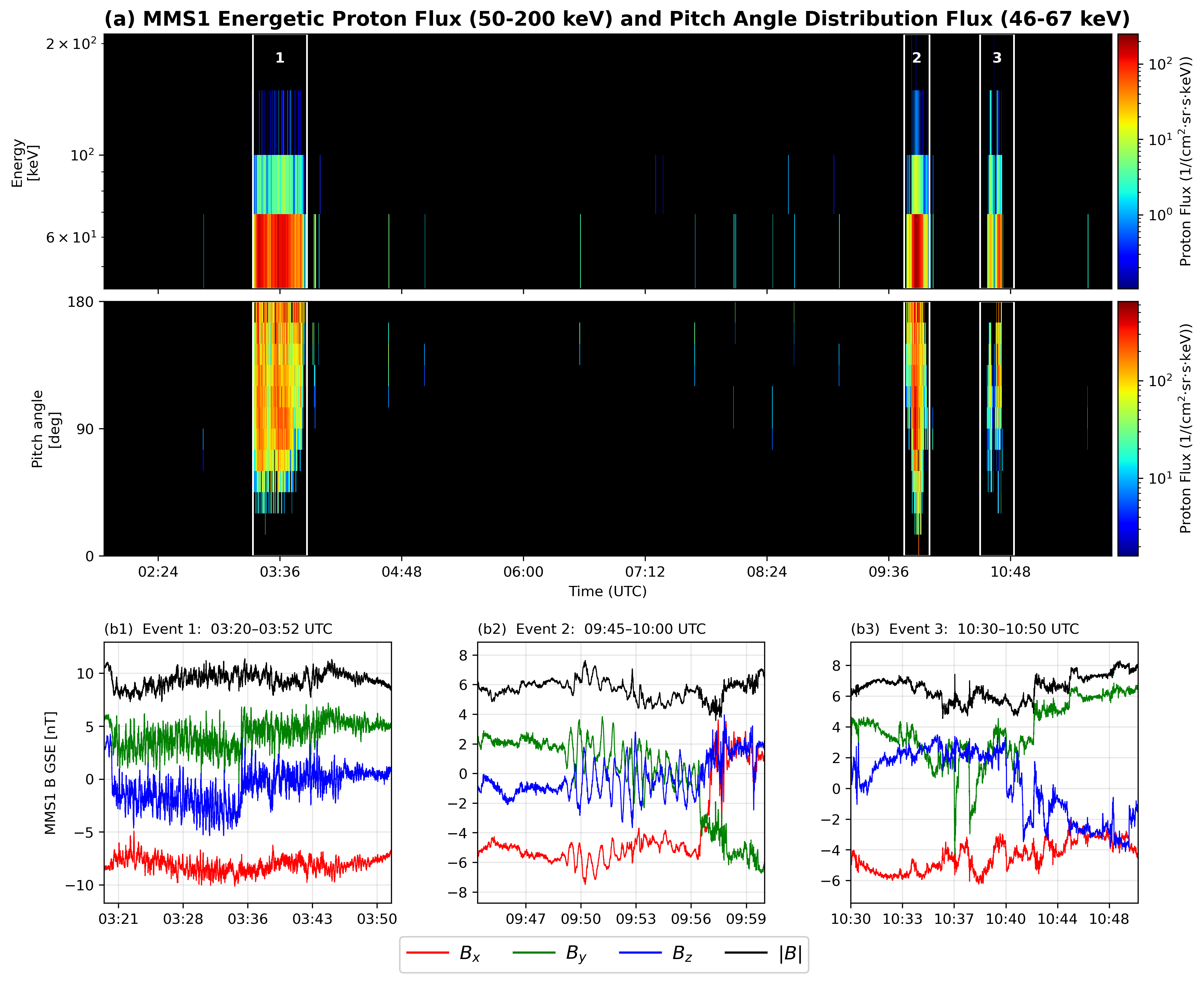}
    \caption{The top panel (Figure 2a) shows the ExTOF proton energies (keV) and the PAD (degrees) as a function of proton flux ($cm^{-2}sr^{-1}s^{-1}keV^{-1}$). There are three energetic particle detections above the ambient background which are labeled 1,2, and 3 occurring between 03:20-03:52, 09:45-10:00, and 10:30-10:50 UTC respectively. These events correspond with changes in the magnetic field timeseries (Figure 2b). In the left and middle panels, we see the presence of sinusoidal activity, indicative of the presence of waves. The rightmost panel shows signs of magnetic discontinuities. The magnetic field magnitude is denoted in black, the field in XGSE by red, YGSE in green, and ZGSE in blue. }
\end{figure}

\begin{table}[h]
    \centering
    \begin{tabular}{|c|c|c|}
    \hline\hline
        Average Plasma Parameters & MMS Value & OMNI Value \\
        \hline
        $B$ [nT] & 8.85 & 8.78 \\
        \hline
        $V_{SW}$ [$km/s$] & 401.80 & 405.64 \\
        \hline
        $n_{i}$ [$cm^{-3}$] & 11 & 11.34 \\
        \hline
        $\rho_{i}$ [$km$] & 105 & 49.93 \\
        \hline
        $d_{i}$ [$km$] & 68.8 & 73.13 \\
        \hline
    \end{tabular}
    \caption{The characteristic mean plasma parameters for the solar wind averaged between the four MMS spacecraft (February 21, 2019, 01:52 - 11:48 UTC) compared with OMNI's measurements. MMS was approximately 28.3 $R_{E}$ at its upstream apoapsis on the dawn side of the Earth.}
    \label{tab:placeholder}
\end{table}

\subsection{Analysis Techniques}

We begin our analysis by transforming the magnetic field and spacecraft position data from Geocentric Solar Ecliptic (GSE) coordinates to mean-field-aligned coordinates (MFAC). In GSE: Earth resides at the origin, $X_{GSE}$ points towards the Sun, $Y_{GSE}$ lies on the solar ecliptic plane and points against the direction of Earth's orbital trajectory around the Sun, and $Z_{GSE}$ is aligned on Earth's north pole on the ecliptic plane. In the transformed MFAC: $Z_{MFAC}$ is aligned along the local mean magnetic field direction $B_{0}$, $X_{MFAC}$ = $X_{GSE}$ $\times$ $Z_{MFAC}$, and $Y_{MFAC}$ = $Z_{MFAC}$ $\times$ ($X_{GSE}$ $\times$ $Z_{MFAC}$). Henceforth, we drop the "MFAC" subscript. 
 
\subsubsection{Multi-spacecraft Analysis Techniques}
The heterogeneous nature of turbulence makes it difficult to fully characterize its behavior with a single measurement. One way this has been overcome is the use of Taylor's hypothesis \citep{taylor1938spectrum}, wherein observed temporal lags are converted to spatial ones. While powerful, the approximation breaks down when the underlying assumption that the velocity of the plasma flow is greater than that of the fluctuations no longer holds (e.g. $V_{SW} \simeq V_{A}$), and at high frequencies (e.g. electron kinetic scales \citep{huangTestingTaylorFrozeninflow2019a}). 

The recent proliferation of multi-spacecraft missions has provided new avenues for turbulence studies. Simultaneous measurements at multiple points in space allow us to more directly probe the directional and scale dependent behavior of turbulent fluctuations \citep{HorburyMulti}. Multi-point studies have typically taken on two forms: some have continued to leverage Taylor's hypothesis \citep{heTwodimensionalCorrelationFunctions2011,huangMultiSpacecraftMeasurementAnisotropic2021,osmanMultispacecraftMeasurementAnisotropic2006}, while others have utilized direct two-point measurements between spacecraft \citep{bandyopadhyayDirectMeasurementSolarwind2020,chasapisScalingAnisotropySolar2020,chhiberHigherOrderTurbulenceStatistics2018,matthaeusSpatialCorrelationSolarWind2005}. We adopt the latter approach in this study.

We define the two point estimate for the cross-correlation function as the following:

\begin{equation}
    R(r,\theta) = \langle\delta\mathbf{B}_1(t) \cdot\delta\mathbf{B}_2(t) \rangle_t
\end{equation}

and its normalized form:

\begin{equation}
    C(r, \theta) = \frac{\langle \delta\mathbf{B}_1(t) \cdot \delta\mathbf{B}_2(t) \rangle_t}{\sqrt{\langle |\delta\mathbf{B}_1(t)|^2 \rangle_t \cdot \langle |\delta\mathbf{B}_2(t)|^2 \rangle_t}}
\end{equation} 
where $\langle... \rangle$ denotes a time average.

In equations 1 and 2, $\delta\mathbf{B}_1(t)$ and $\delta\mathbf{B}_2(t)$ are the magnetic field fluctuations measured simultaneously from spacecraft 1 and 2 respectively; $r$ is the magnitude of the spacecraft separation vector; and $\theta$ is the angle between the separation vector and the local mean magnetic field. The correlation is computed as a time average over the analysis interval. Equation 2 normalizes the cross-correlation by the product of the root mean squared (RMS) fluctuation amplitudes at each spacecraft, yielding a normalized correlation value between -1 and 1. We will compute the two-point estimate for the cross-correlation function over a 20-second interval for each spacecraft pair in the following analysis (Section 3).

In addition to cross-correlation functions, we utilized the second-order structure function as an internal consistency check. The second order structure function has the form:

\begin{equation}
    S_2(r,\theta) = \left\langle \left| \delta\mathbf{B}_1(t) - \delta\mathbf{B}_2(t) \right|^2 \right\rangle_t
\end{equation}

and its normalized form:

\begin{equation}
    S_2^{\rm norm}(r,\theta) = \frac{\left\langle \left| \delta\mathbf{B}_1(t) - \delta\mathbf{B}_2(t) \right|^2 \right\rangle_t}{\left\langle |\delta\mathbf{B}_1(t)|^2 \right\rangle_t + \left\langle |\delta\mathbf{B}_2(t)|^2 \right\rangle_t}.
\end{equation}

Equations 3 and 4 define the time averaged mean-square difference between the magnetic field fluctuations measured simultaneously at spacecraft 1 and 2. Equation 4 is normalized by the sum of the time averaged mean-squared fluctuation amplitudes (i.e., variances) at each spacecraft. Equation 5 shows the relationship between the second-order structure function and the cross-correlation function: the normalization factor corrects differences in RMS amplitude between the two spacecraft. In the limit of equal fluctuation power between both spacecraft ($\left\langle |\delta\mathbf{B}_1(t)|^2 \right\rangle_t \approx \left\langle |\delta\mathbf{B}_2(t)|^2 \right\rangle_t$), this reduces to Equation 6.
Using Equations 1-6, we compute the cross-correlation function for each of the six MMS spacecraft pairs, with the structure function derived correlation serving as an independent consistency check on the results (Appendix A, Figure 9). 

\begin{equation}
    C(r,\theta) = \left[1 - S_2^{\rm norm}(r,\theta)\right] \frac{\left\langle |\delta\mathbf{B}_1(t)|^2 \right\rangle_t + \left\langle |\delta\mathbf{B}_2(t)|^2 \right\rangle_t}{2\sqrt{\left\langle |\delta\mathbf{B}_1(t)|^2 \right\rangle_t \left\langle |\delta\mathbf{B}_2(t)|^2 \right\rangle_t}}
\end{equation}

\begin{equation}
    C(r,\theta) = 1 - S_2^{\rm norm}(r,\theta)
\end{equation}

\section{Turbulent Anisotropy Analysis}

Figure 3 estimates the normalized cross-correlation function $C(r,\theta)$ of the full magnetic fluctuation trace as a function of the separation distance of the spacecraft on the left and the separation angle $\theta$ on the right. Each point in the plot represents the time averaged correlation value computed over a single 20-second sub-interval. The six MMS spacecraft pairs are denoted by color: blue (MMS 1-2), green (MMS 1-3), red (MMS 1-4), cyan (MMS 2-3), magenta (MMS 2-4), and orange (MMS 3-4). In the left panel, we observe a systematic decrease in correlation values as the separation distance increases between the spacecraft. Concurrently, the right plot shows high correlation at parallel separations ($\theta\approx 0^{\circ}/180^{\circ} $) with a decrease in correlation as the separation approaches the perpendicular ($\theta\approx 90^{\circ}$). 

\begin{figure}[h]
    \centering
    \includegraphics[width=0.85\linewidth]{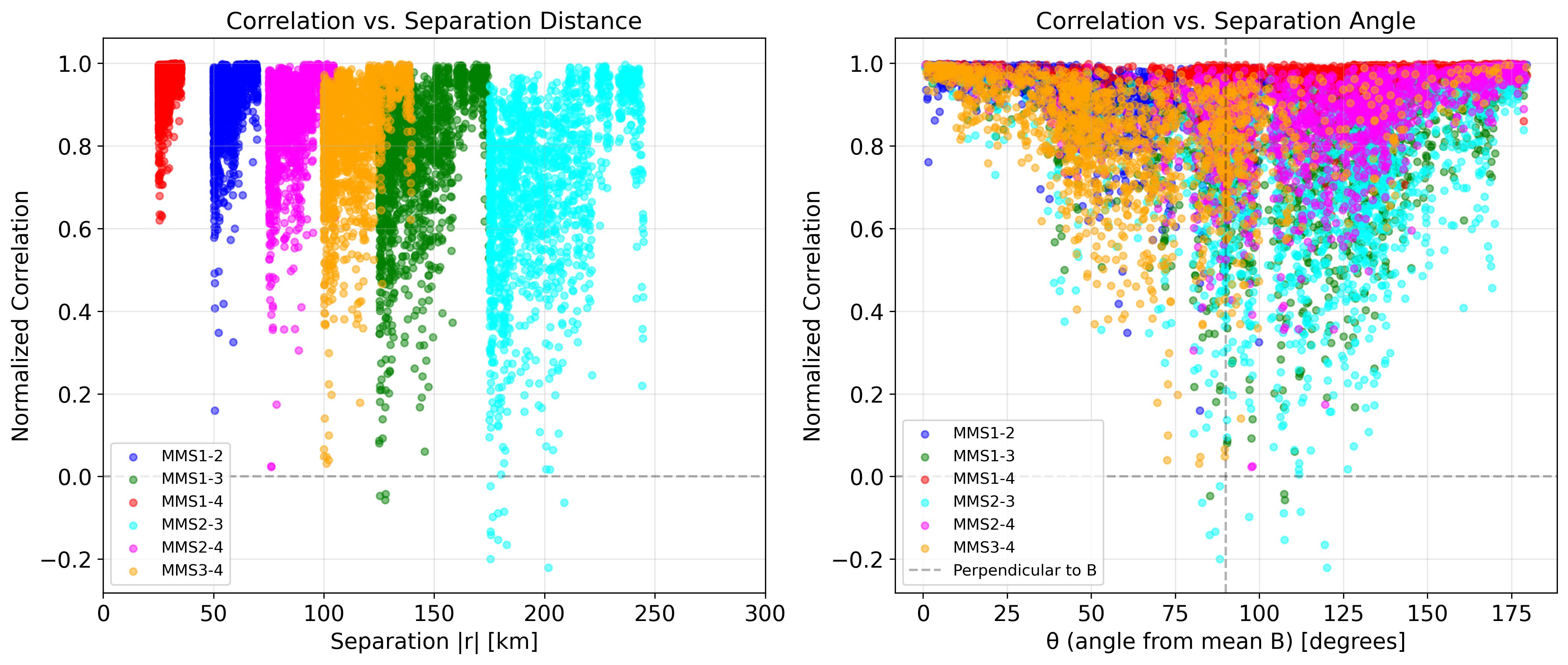}
    \caption{The left panel of Figure 3 displays the normalized cross-correlation function $C(r,\theta)$ for the full fluctuation trace plotted against MMS spacecraft separation distance. Each dot represents the time averaged correlation value computed over a single 20-second sub-interval. The dots colors represent different MMS pairings: blue (MMS 1-2), green (MMS 1-3), red (MMS 1-4), cyan (MMS 2-3), magenta (MMS 2-4), and orange (MMS 3-4). As separation distances increase, the overall correlation between spacecraft decrease. The right panel depicts the normalized cross-correlation function plotted as a function of  the spacecraft separation angle $\theta$. We can observe high coherence at parallel separation angles that dips and loses cohesion as the separation becomes more perpendicular.}
    \label{fig:placeholder}
\end{figure}

To further examine the coherence dependence on spacecraft separation and angle, Figure 4 bins the trace correlation coefficients by spacecraft separation distance in 50 km increments from 0 - 250 km for all six spacecraft pairs. The binned data are further categorized by angular sector. From left to right: the full angle distribution, parallel ($\theta \approx 0^{\circ}-30^{\circ}$ and $150^{\circ}-180^{\circ}$), oblique ($\theta \approx 30^{\circ}-60^{\circ}$) and $120^{\circ}-150^{\circ}$), and perpendicular ($\theta\approx 60^{\circ}-120^{\circ}$). 

In the parallel separations panel, the correlation remains high across all separation distances, with only a slight decrease as the distance increases. This indicates that the fluctuations are strongly correlated across the local mean magnetic field direction over the range of spacecraft separations. 

As the spacecraft separations become more oblique and perpendicular with respect to the local mean magnetic field, the drop in cohesion with increasing distance becomes more pronounced. The trace turbulent fluctuations lose coherence more rapidly in oblique or perpendicular spacecraft separations when compared to parallel separations with one exception: in the perpendicular panel, the mean correlation value increases slightly between the final two distance bins. 

This deviation is confined to the $80^{\circ}-90^{\circ}$ angular range within the 150-200 km and 200-250 km separation distance bins, both of which are dominated by a single spacecraft pair, MMS 2-3. To assess whether this uptick is the result of physical processes or noise, we repeated the correlation measurement, this time only retaining intervals whose fluctuation amplitude fell in the central third of the overall amplitude distribution. This allowed us to remove amplitude as a confounding variable across separation bins. We found that the correlation uptick vanished, indicating that it reflected the higher signal-to-noise of the fluctuations populating these bins instead of a genuine increase in spatial correlation. Examining each spacecraft pair's characteristic correlation (average correlation over all intervals), we find a clear monotonic decrease in correlation with increasing average pair separation across all six spacecraft pairs. This trend is quantified by the Pearson coefficient, a statistical measure of linear association, and the Spearman coefficient; a measure of monotonic association (Pearson: $r$ = -0.999, Spearman: $r_{s}$ = -1.000) \citep{haukeComparisonValuesPearsons2011}. This provides strong support for genuine distance dependent decorrelation independent of binning approach. The exact average correlation values for each distance and their associated separation orientation can be seen in Table 2.  

Figure 4 and Table 2, demonstrate that correlations are higher for separations aligned parallel with the local mean magnetic field than those across it. This indicates that turbulent fluctuations are elongated along the local mean magnetic field direction and compact across it. 
In Fourier space, this corresponds to wavevector anisotropy, $k_{\perp}\gg k_{\parallel}$, the behavior typically expected from anisotropic MHD turbulence \citep[e.g.][]{ goldreichTheoryInterstellarTurbulence1995,oughtonInfluenceMeanMagnetic1994a,shebalinAnisotropyMHDTurbulence1983a} and more specifically, an expected signature of quasi-two-dimensional (2D) dominated turbulence \citep{Bieber1996,smithOBSERVATIONALCONSTRAINTSROLE2011a}.

\begin{figure}
    \centering
    \includegraphics[width=1\linewidth]{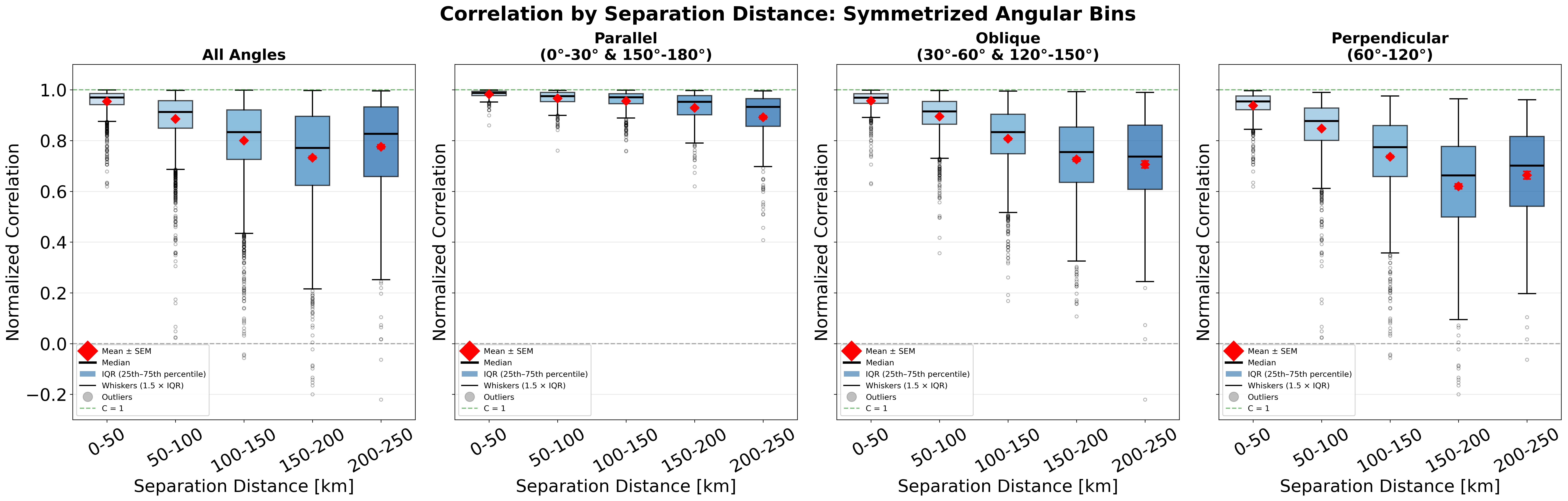}
    \caption{Figure 4 displays box and whisker plots of the normalized trace correlation, binned by separation distance for four angular spacecraft orientations. From left to right: all angular orientations, followed by parallel ($0^{\circ}-30^{\circ} \ \text{and} \  150^{\circ}-180^{\circ}$), oblique ($30^{\circ}-60^{\circ}\ \text{and} \ 120^{\circ}-150^{\circ}$), and perpendicular separations. The red diamonds represent the mean $\pm$ the standard error of the mean (SEM), the solid black line denotes the median of the data, the blue boxes span the interquartile range (IQR) of the data, the whiskers extend to $1.5 \times$ the IQR and the gray dots denote statistical outliers. There is an overall trend of decreasing as the spacecraft separations increase, however the speed of the falloff depends on angular orientation. At parallel alignments, correlation remains high despite the slight decrease as the spacecraft separate. In the oblique case we see a larger decrease in correlation as the distance increases. Perpendicular separations show the largest decrease of the three, with one exception. There is a slight increase in the mean correlation value between the final two distance bins.}
    \label{fig:placeholder}
\end{figure}

\begin{deluxetable*}{lcccccc}][h]
\tablecaption{Mean Correlation by Separation Distance and Symmetrized Angular Bin\label{tab:corr_bins}}
\tablehead{
\colhead{} & \multicolumn{2}{c}{Parallel} & \multicolumn{2}{c}{Oblique} & \multicolumn{2}{c}{Perpendicular} \\
\colhead{} & \multicolumn{2}{c}{($0^\circ$--$30^\circ$ \& $150^\circ$--$180^\circ$)}
           & \multicolumn{2}{c}{($30^\circ$--$60^\circ$ \& $120^\circ$--$150^\circ$)}
           & \multicolumn{2}{c}{($60^\circ$--$120^\circ$)} \\
\cline{2-3}\cline{4-5}\cline{6-7}
\colhead{Distance} & \colhead{$C$} & \colhead{$N$} & \colhead{$C$} & \colhead{$N$} & \colhead{$C$} & \colhead{$N$}
}
\startdata
0--50 km    & $0.983 \pm 0.017$ & 311 & $0.957 \pm 0.045$ & 633  & $0.938 \pm 0.056$ & 643  \\
50--100 km  & $0.966 \pm 0.032$ & 490 & $0.895 \pm 0.083$ & 1202 & $0.847 \pm 0.120$ & 1344 \\
100--150 km & $0.956 \pm 0.042$ & 458 & $0.807 \pm 0.131$ & 1145 & $0.737 \pm 0.169$ & 1236 \\
150--200 km & $0.929 \pm 0.067$ & 311 & $0.725 \pm 0.170$ & 570  & $0.620 \pm 0.218$ & 503  \\
200--250 km & $0.892 \pm 0.110$ & 296 & $0.706 \pm 0.192$ & 196  & $0.664 \pm 0.200$ & 184  \\
\enddata
\tablecomments{Table 2 presents the detailed correlation data in Figure 4, listing the mean correlation value $C$, standard deviation and the number of data points, $N$ for each bin. With the exception of the final two perpendicular distance bins, the uncertainty increases with separation distances.}
\end{deluxetable*}

In order to reveal the full anisotropic structure of the turbulent fluctuations, a 2D correlation contour plot is often used \citep{matthaeusEvidencePresenceQuasitwodimensional1990}.
Figure 5 presents such a contour, resolving the spacecraft separation vector into its parallel ($r_{\parallel}$) and perpendicular ($r_{\perp}$) components relative to the local mean magnetic field. The normalized correlations between all six pairs of spacecraft are placed on a single ($r_{\parallel}$,$r_{\perp}$) grid. We assume the correlation is symmetric in $r_{\parallel}$, since two spacecraft within a given pair are interchangeable: $C(r_{\parallel},r_{\perp})=C(-r_{\parallel},r_{\perp})$. This allows us to mirror data points across $r_{\parallel}=0$. Computed correlation functions are binned into a 15 $\times$ 15 grid and averaged within each cell. Cells containing fewer than 10 data points are masked to avoid excessive interpolation in sparsely populated regions. When drawing the contour lines, a light Gaussian smoothing is applied for visual clarity. 

The resulting contour plot for the magnetic correlation trace shows that coherence is maintained out to large $r_{\parallel}$, while falling off more rapidly at larger $r_{\perp}$. This suggests that ion-kinetic turbulent fluctuations are elongated along the local mean magnetic field and more compact across it.

\begin{figure}[H]
    \centering
    \includegraphics[width=0.5\linewidth]{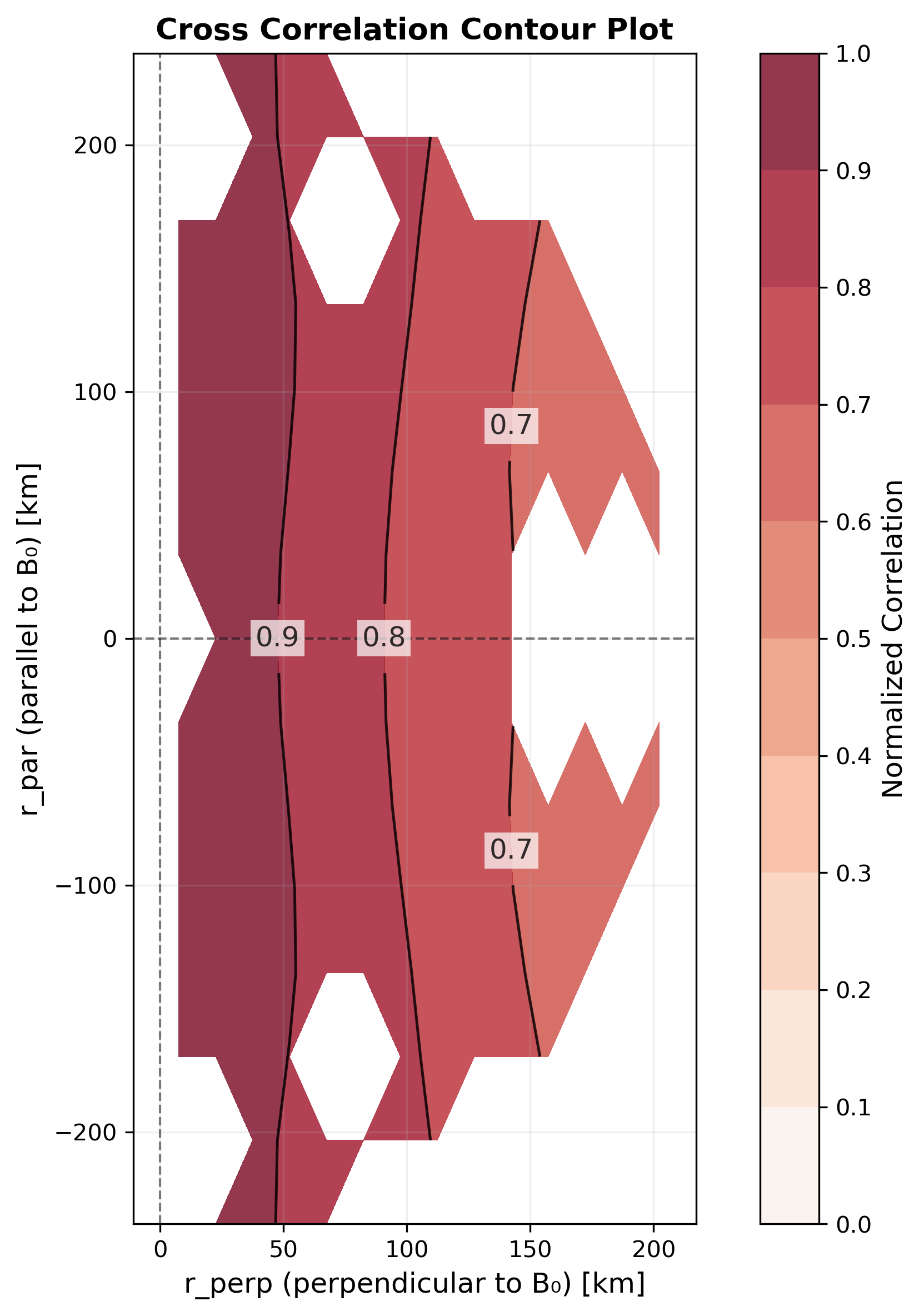}
    \caption{A two-dimensional correlation contour plot for the magnetic field trace that decomposes the spacecraft separation vector into parallel ($r_{\parallel}$) and perpendicular ($r_{\perp}$) components. The color bar on the right denotes the mean correlation value in the bin ranging from dark red (C = 1) to dark blue (C = -1). Correlation remains high ($\sim0.9$) in the $r_{par}$ direction while decreasing in the $r_{perp}$ direction.}
    \label{fig:placeholder}
\end{figure}

To further investigate this anisotropy, we decomposed the trace fluctuations into their mean field aligned components: $\delta B_{X},\delta B_{Y}, \ \text{and} \ \delta B_{Z}$.
Figures 6a-c show the normalized cross-correlation values plotted against separation distances (left panel) and the angle $\theta$ (right panel) for the transverse (X, Y) and compressional (Z) component fluctuations. Here, X is orthogonal to both the solar wind radial direction and the local mean magnetic field, whereas Y is the transverse component where the magnetic field fluctuations have a projection onto the solar wind radial direction.

When comparing correlation values against the separation distances we see that the compressional component (Figure 6c) exhibits lower average correlation values when compared to the transverse components (Figures 6a-b). Within the transverse components, Y (Figure 6b), the component with a projection onto the solar wind radial direction, appears to have a lower overall correlation average than X (Figure 6a) which is orthogonal to the flow. This points to the presence of anisotropy in the fluctuations within the plane transverse to the local mean magnetic field. Examining the plots showing the correlation versus separation angle, we see that the transverse components begin at high correlations at parallel spacecraft separations before decreasing as the separations become more perpendicular; mirroring the trend seen in the trace fluctuations. The compressive component by contrast, display lower correlations at small separations angles and decreases further at perpendicular separations relative to X and Y. 
Consistent with our observations of separation distances, Y exhibits slightly lower correlations throughout when compared to X, indicating that perpendicular fluctuations are not entirely gyrotropic.

In Figures 3 and 6, a small number of negative correlation values are observed. These are a tiny fraction (less than 2\% of the intervals of any component) and are consistent with statistical noise. Because the fluctuations are temporally correlated within each 20-second sub-interval, the number of statistically independent samples in that interval is much smaller than the number of magnetic field measurements within it. To account for this, we estimate the uncertainty in each interval's correlation with a moving-block bootstrap. The bootstrap resamples contiguous blocks of that interval's timeseries, with each block's length set to approximately twice the interval's decorrelation time, to preserve temporal correlation. Only 42 of the total 297 negative correlation values across the trace and components ($\sim14\%$) are significantly below zero at 95\% confidence. The significant negative correlations appear in the compressive (Z) or flow-projected (Y) components at the largest perpendicular separations and do not seem to exhibit characteristics typical to current sheets (no inter-spacecraft field rotation, magnetic field magnitude depression, or increment variance relative to the bulk population). 

\begin{figure}[H]
    \centering
    \begin{subfigure}[b]{.75\textwidth}
        \centering
        \includegraphics[width=\textwidth]{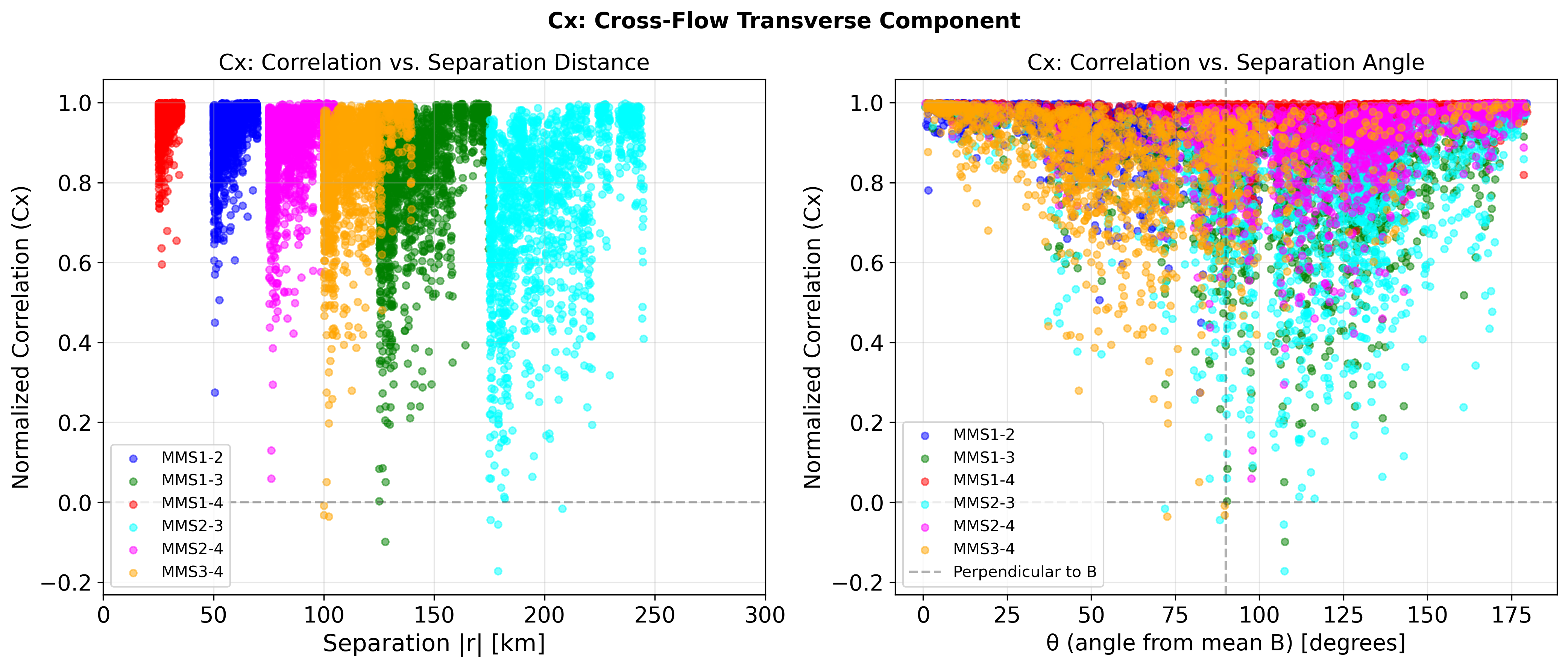}
        \caption{}
        \label{fig:sub1}
    \end{subfigure}
    \hfill
    \begin{subfigure}[b]{0.75\textwidth}
        \centering
        \includegraphics[width=\textwidth]{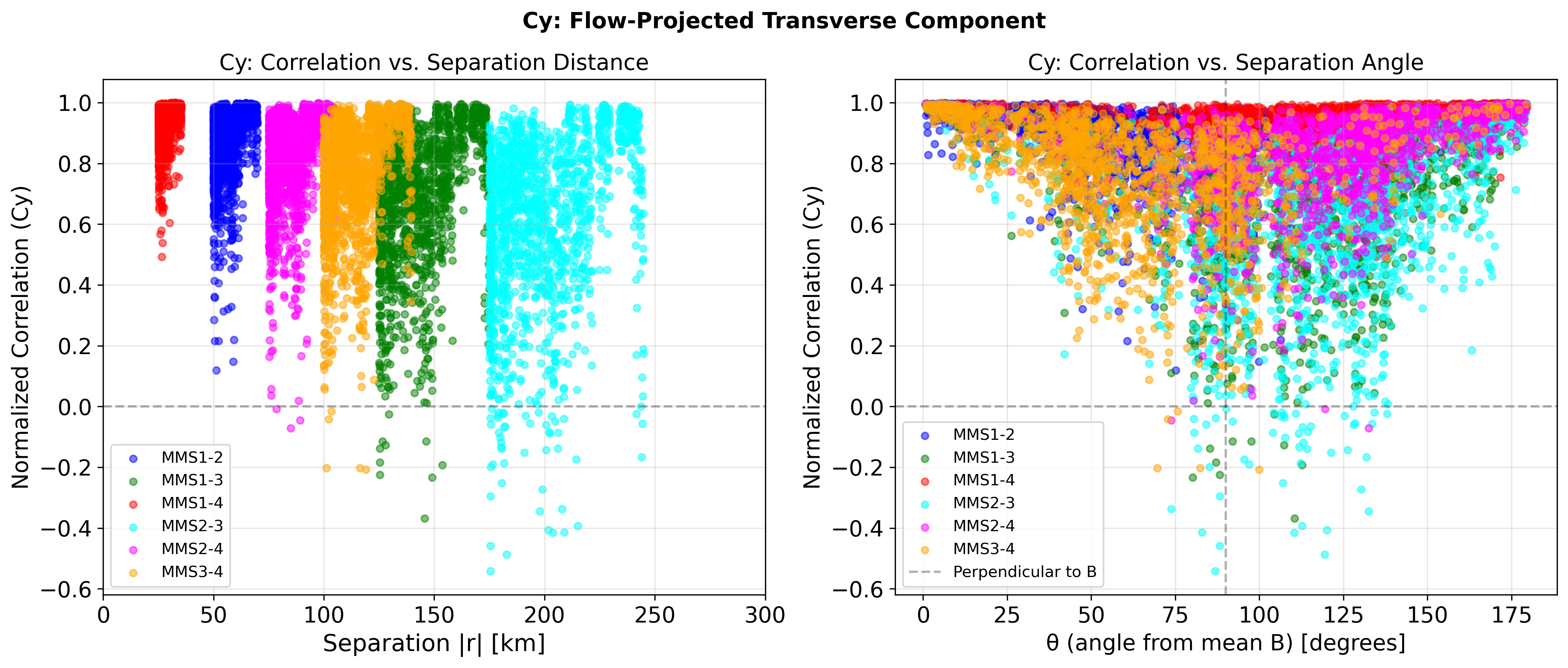}
        \caption{}
        \label{fig:sub2}
    \end{subfigure}
    \hfill
    \begin{subfigure}[b]{0.75\textwidth}
        \centering
        \includegraphics[width=\textwidth]{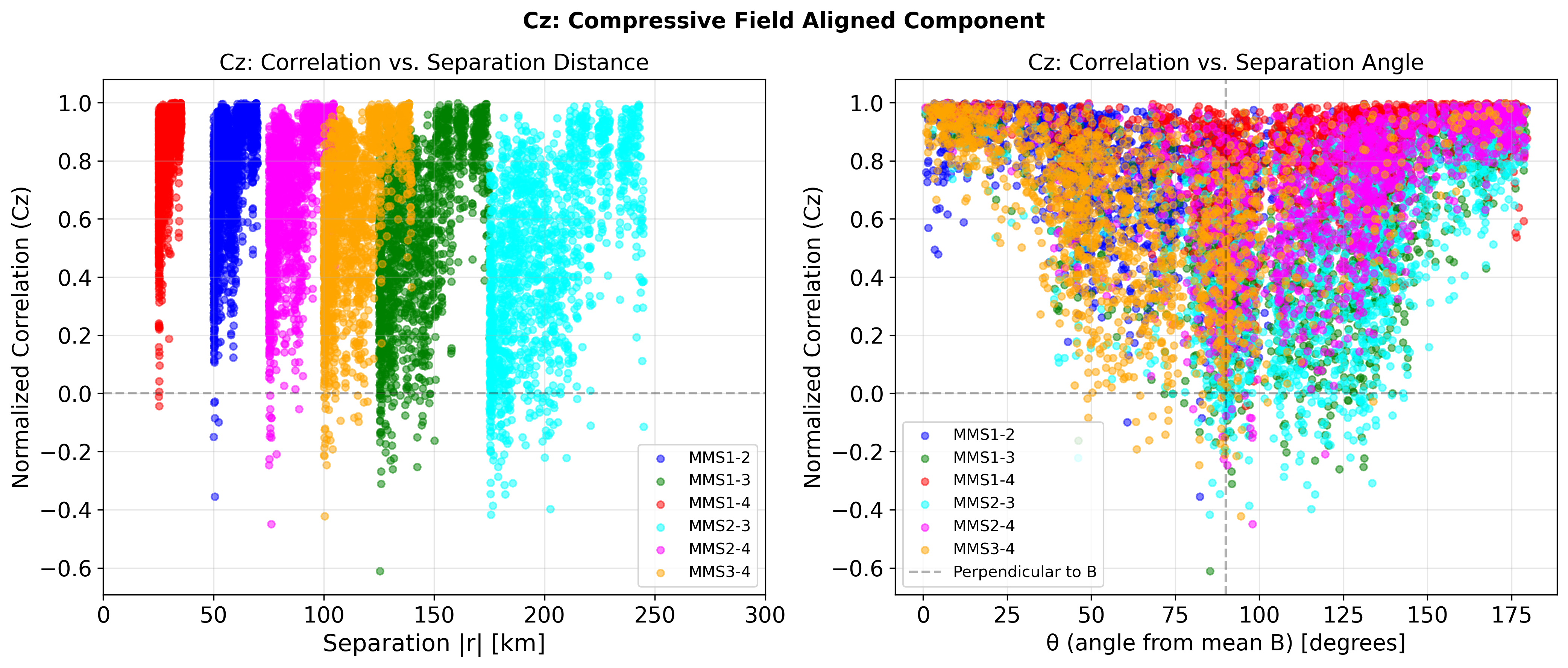}
        \caption{}
        \label{fig:sub2}
    \end{subfigure}
    \caption{The normalized cross correlation value plotted against the separation distances (left) and angle $\theta$ (right) for the transverse (Figure 6a-b) and compressional (Figure 6c) component fluctuations. X is the component with magnetic fluctuations orthogonal to the solar wind radial direction and Y is the component where fluctuations have a projection onto the radial direction, and Z is the compressive component aligned with the mean field. The compressional fluctuations display a systematically lower correlation value than the transverse components. X and Y are transverse components.}
    \label{fig:main}
\end{figure}

Figures 7a-c present the component-resolved analog of Figure 4, applying the same distance-binning and symmetrized angular divisions (parallel: $0^{\circ}-30^{\circ} \ \text{and} \ 150^{\circ}-180^{\circ}$, oblique: $30^{\circ}-60^{\circ}\ \text{and} \ 120^{\circ}-150^{\circ}$, and perpendicular: $60^{\circ}-120^{\circ}$). 

Anisotropies persist between compressive and transverse components and within the transverse components themselves. In the X (cross-flow) component (Figure 7a), correlation remains high at parallel spacecraft orientations even as spacecraft separation increases. As the separation  becomes increasingly oblique and ultimately perpendicular to the local mean field, coherence decreases more rapidly with increasing spacecraft separations. As with the trace correlation (Figure 4), this trend reverses in the final two perpendicular distance bins, where the mean correlation increases slightly.

The Y (flow-projected) component (Figure 7b) shows a similar pattern, with coherence remaining high across parallel spacecraft separations but decreasing as the orientation becomes more perpendicular. Unlike the trace correlation and the X and Z components (Figures 4, 7a, 7c), Y does not exhibit an upturn in the final two perpendicular distance bins. Instead, average correlation values continue to decrease as separation distances increase.

The compressive component (Z) (Figure 7c) displays the lowest overall correlation across all orientations, with the same trend of coherence decreasing as spacecraft separation increases. As with the trace correlation and X component (Figures 4, 7a), this trend reverses in the final two perpendicular distance bins, indicating that the irregularity is present in the compressional and the transverse component orthogonal to the solar wind radial direction.

\begin{figure}[H]
    \centering
    \begin{subfigure}[b]{.9\textwidth}
        \centering
        \includegraphics[width=\textwidth]{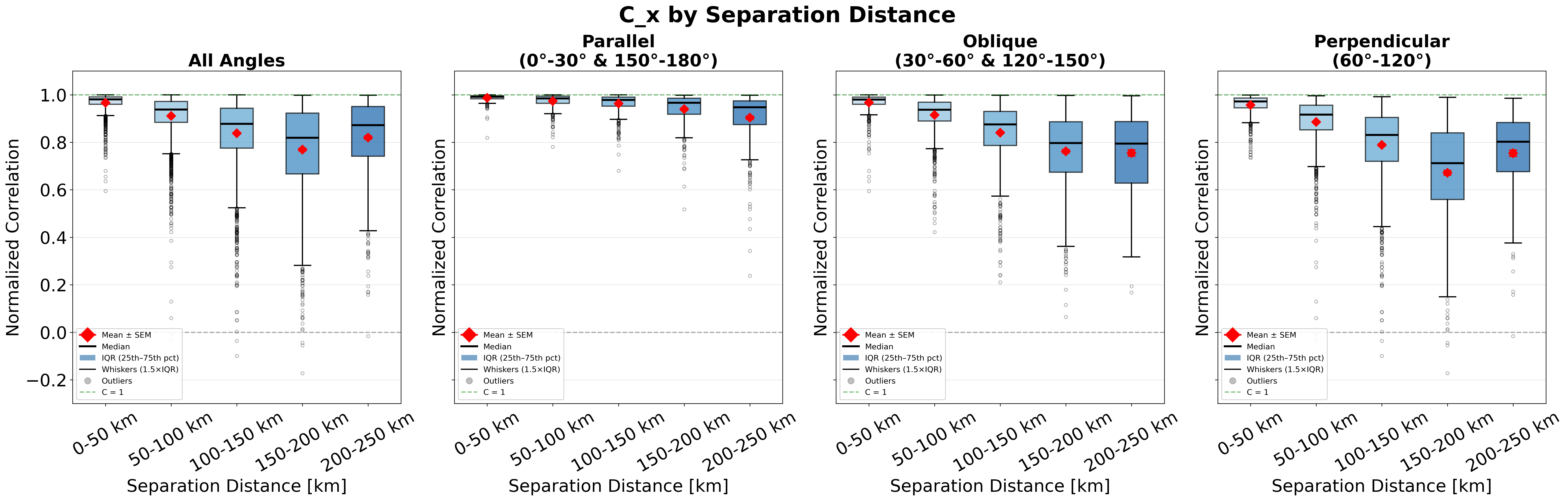}
        \caption{}
        \label{fig:sub1}
    \end{subfigure}
    \hfill
    \begin{subfigure}[b]{0.9\textwidth}
        \centering
        \includegraphics[width=\textwidth]{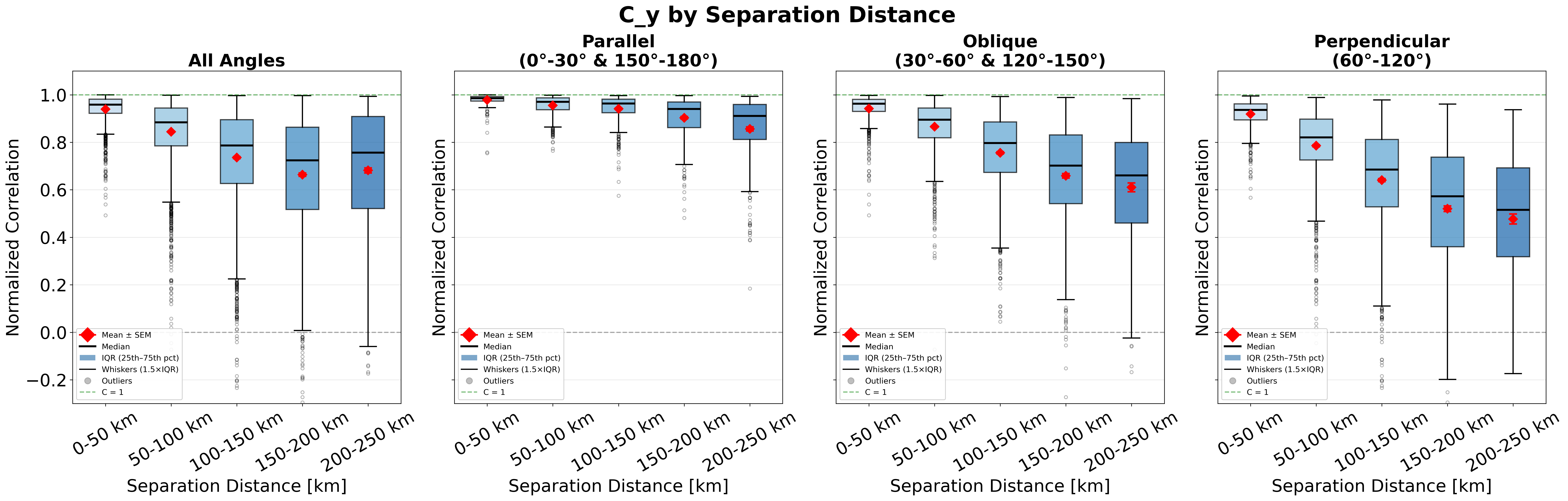}
        \caption{}
        \label{fig:sub2}
    \end{subfigure}
    \hfill
    \begin{subfigure}[b]{0.9\textwidth}
        \centering
        \includegraphics[width=\textwidth]{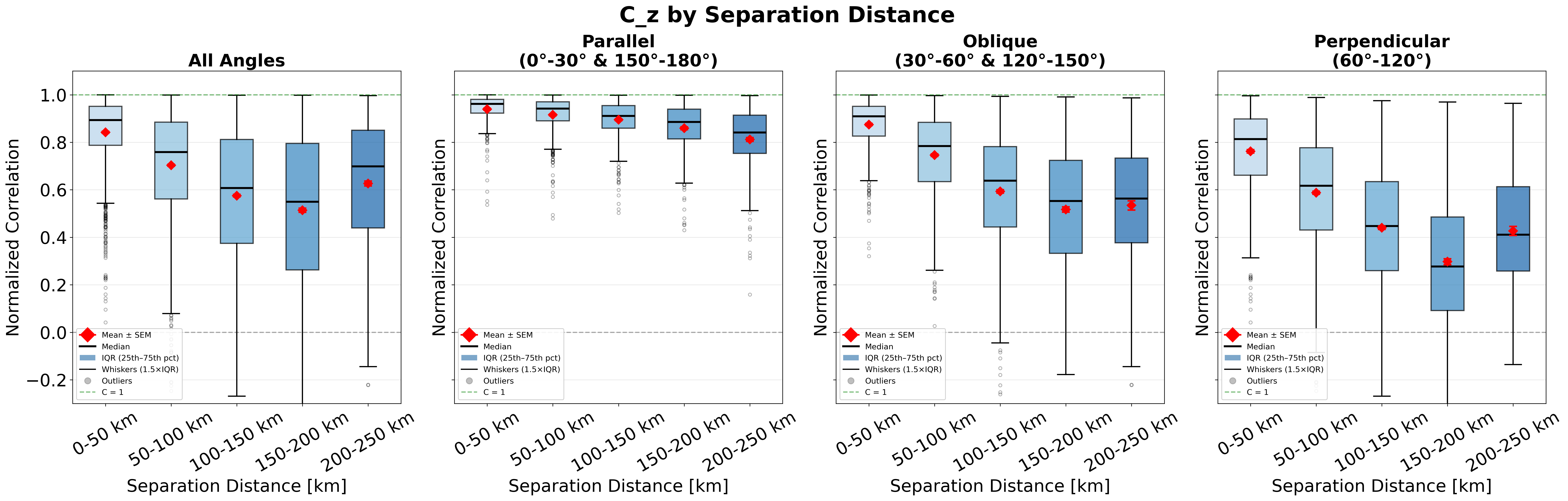}
        \caption{}
        \label{fig:sub2}
    \end{subfigure}
    \caption{The box and whisker plots of the normalized correlation function for the transverse (Figure 7a-b) and the compressional (7c) component. The compressional component shows the overall lowest correlation values and the largest decrease in correlation as the spacecraft orientation goes from parallel to perpendicular separations.}
    \label{fig:main}
\end{figure}

The component-resolved correlation contours (Figures 8a-c) further supports the idea that  turbulence is predominatly 2D at ion-kinetic scales. All three component plots show correlation contours elongated along $r_{\parallel}$ direction and compressed along $r_{\perp}$, consistent with the anisotropic 2D dominated structures as we saw in the trace correlation (Figure 5). The degree of the anisotropies vary among the three components. $\text{C}_{X}$ (Figure 8a) shows the most widely spread contours, with high correlation extending furthest into $r_{\parallel}$ and $r_{\perp}$. $\text{C}_{Y}$ (Figure 8b) shows a similar overall structure to $\text{C}_{X}$, albeit more tightly packed in $r_{\perp}$; correlation values are lower at comparable $r_{\perp}$ separations. $\text{C}_{Z}$ (Figure 8c) is the most compressed of the three contours. It displays lower average correlation values that fall off more rapidly in the $r_{\perp}$ direction compared to the other components. The pattern of the contours in Figures 8a-c suggest that while the anisotropic, quasi-2D dominated turbulent structure is present, the overall correlation length is largest in the transverse fluctuations and is comparatively smaller in the compressional component. To more directly quantify this quasi-2D dominated picture, we plotted the correlation length as a function of angle for the trace and mean field aligned components against two idealized geometric limits, pure slab ($k_{\parallel}B_{0}$) and pure 2D ($k_{\perp}B_{0}$) reference curves (Figure 9).

\begin{figure}[H]
    \centering
    \begin{subfigure}[b]{.32\textwidth}
        \centering
        \includegraphics[width=\textwidth]{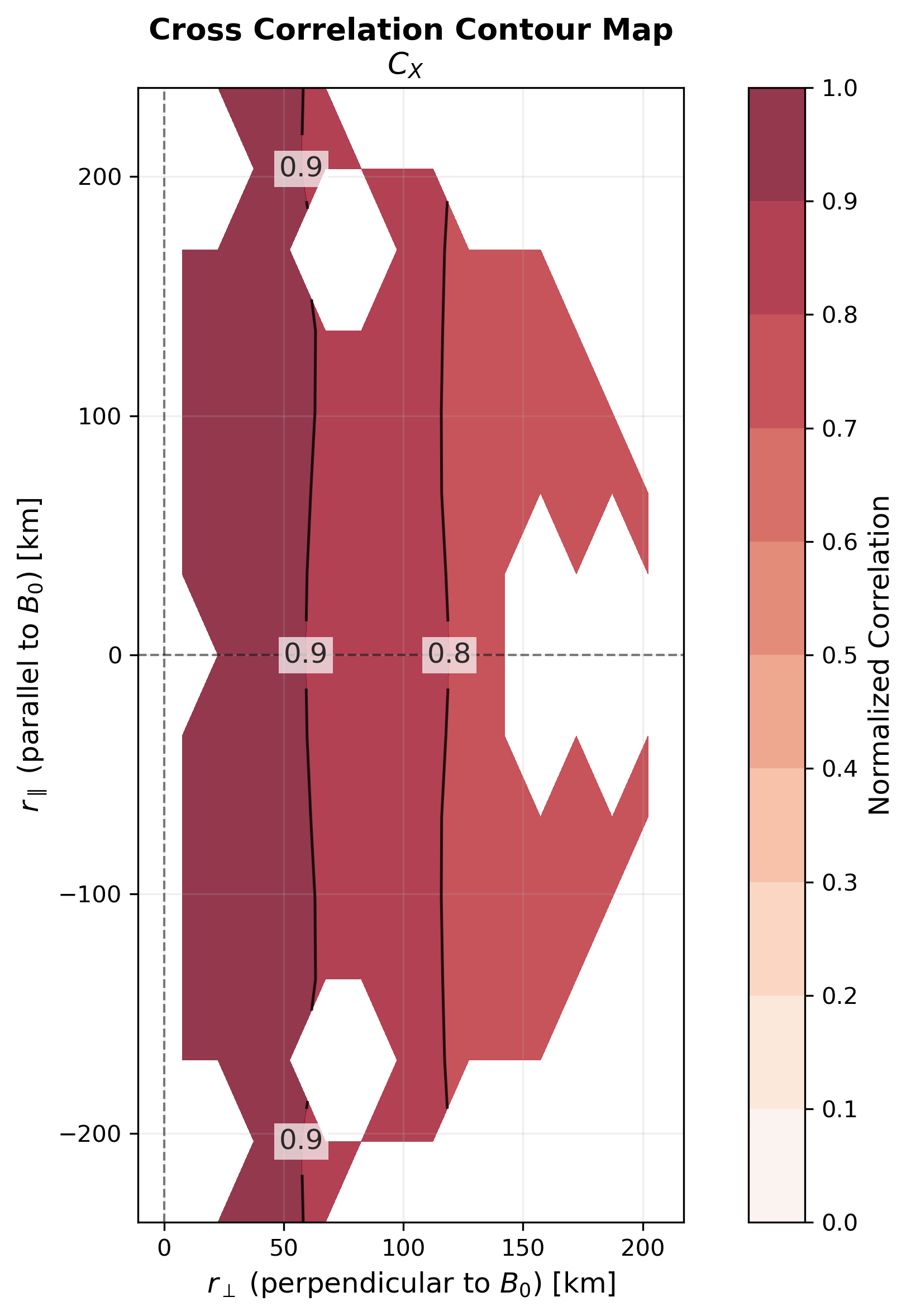}
        \caption{}
        \label{fig:sub1}
    \end{subfigure}
    \hfill
    \begin{subfigure}[b]{0.32\textwidth}
        \centering
        \includegraphics[width=\textwidth]{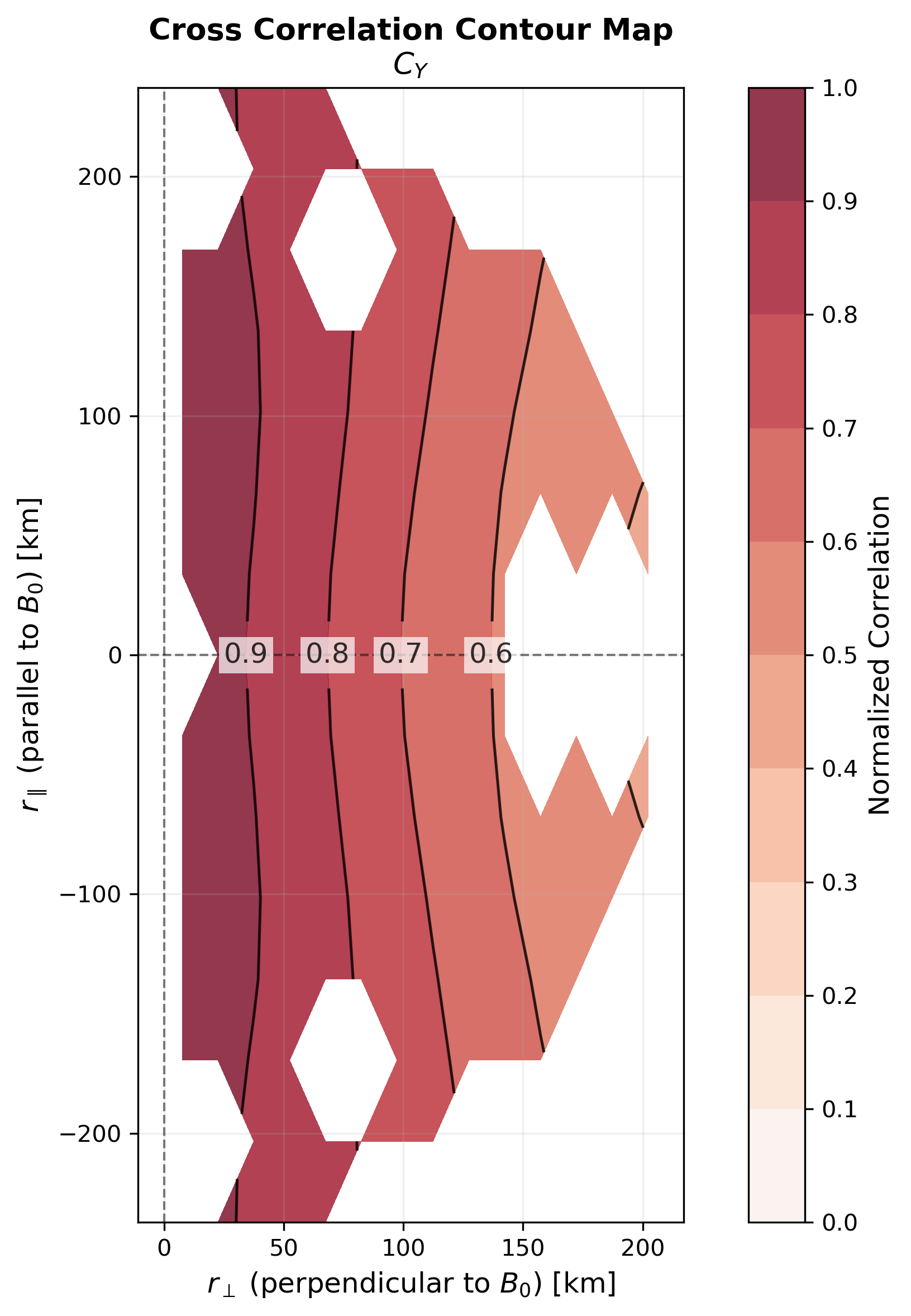}
        \caption{}
        \label{fig:sub2}
    \end{subfigure}
    \hfill
    \begin{subfigure}[b]{0.32\textwidth}
        \centering
        \includegraphics[width=\textwidth]{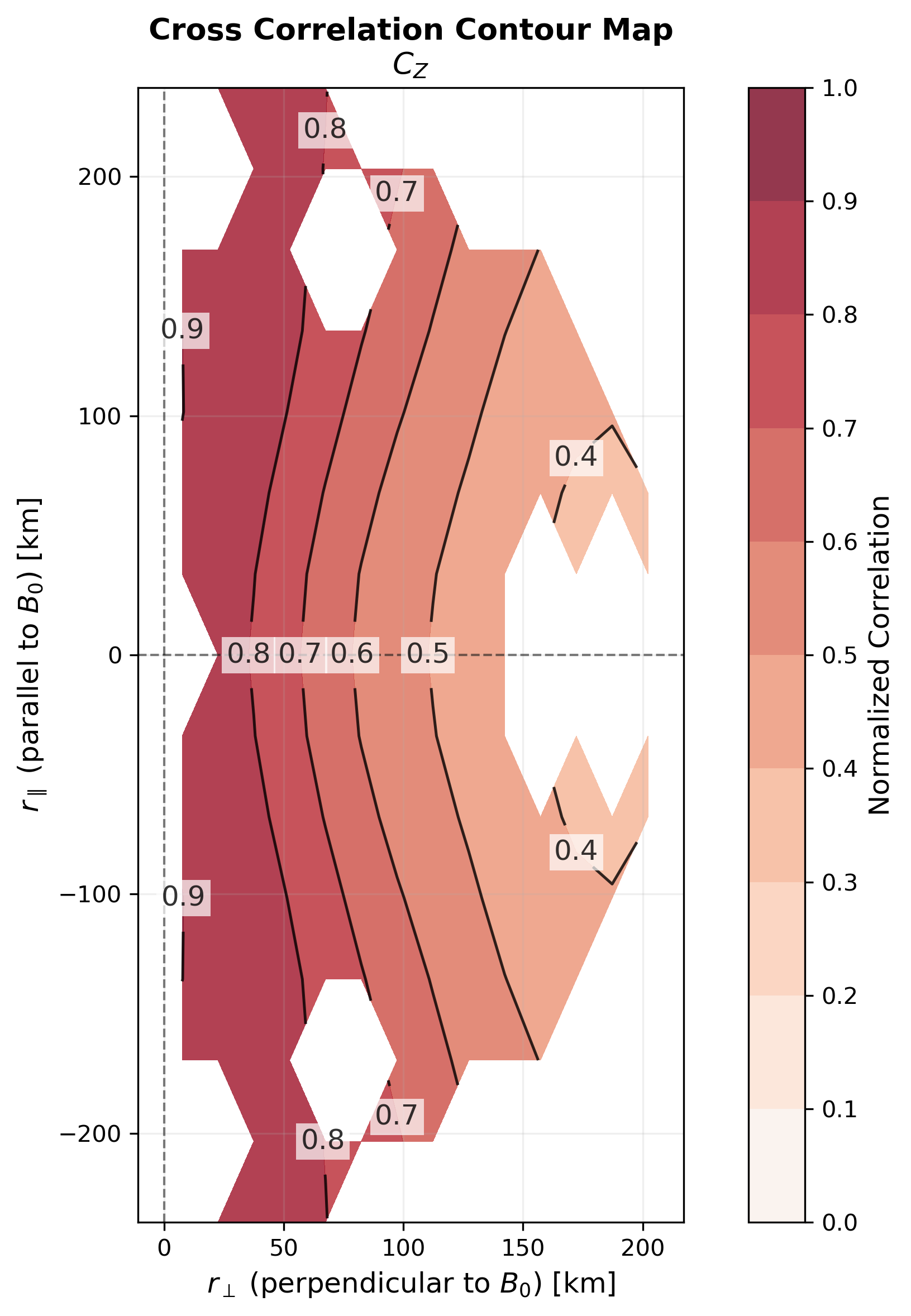}
        \caption{}
        \label{fig:sub2}
    \end{subfigure}
    \caption{The 2D component resolved correlation contours for the transverse (Figure 8a-b) and compressional (Figure 8c) components. The spacecraft separation vector is decomposed into parallel ($r_{\parallel}$) and perpendicular ($r_{\perp}$) components. $C_{X}$ (Figure 8a) displays high correlation values extending furthest into $r_{\parallel}$ and retains the highest cohesion out into $r_{\perp}$. $C_{Y}$ (Figure 8b) is more tightly packed in the $r_{\perp}$ direction than $C_{X}$. $C_{Z}$ (Figure 8c) is the most compressed of the three, with correlation values falling off faster than either of the transverse components.}
    \label{fig:main}
\end{figure}

The standard correlation length is typically defined when a signal loses coherence past the value of $1/e$. However, given the limited spacecraft separation distances accessible between the four MMS spacecraft (eg. $\sim10\text{'s to}  \  \sim250\ \text{km}$), correlations in several angular bins --- particularly in parallel separation orientations --- do not decay to $1/e$ within the sampled range (see Table 3). We instead adopt a pseudo-correlation length $L(\theta)$, using a threshold of $C = 0.85$. The choice of C = 0.85 represents the coherence scale—the scale at which turbulent structures remain highly correlated—rather than the typical decay scale $1/e$ where correlations have substantially degraded. In studies of anisotropic turbulence, the coherence scale is often more physically meaningful because it characterizes the regime where energy-containing eddies retain their organized structure \citep{matthaeusLowFrequency$frac1f$Noise1986a}, although here we use it to study the much smaller scales of the dissipation range. This choice allows us to probe the underlying turbulent behavior. In particular, it allows us to determine if $L(\theta)$ scales like slab ($1/cos(\theta)$) or 2D ($1/sin(\theta)$) turbulence (see Figure 9), and to quantify how well the data agree with these theoretical curves (Table 4). We verified that our qualitative results are robust to threshold choice by testing $C = 0.75, 0.80, \text{and} \ 0.90$; in all cases, the anisotropy ratio (parallel vs. perpendicular correlation lengths) remains consistent with quasi-2D dominance (see Appendix B, Figure 11 for 0.75 example).

\begin{table}[H]
\centering
\caption{Fraction of Angular Bins with a Valid Threshold Crossing \label{tab:threshold_coverage}}
\begin{tabular}{l|cccccccc}
\hline\hline
 & \multicolumn{8}{c}{Threshold Value, $C$} \\
\cline{2-9}
Quantity & 0.368 & 0.50 & 0.60 & 0.70 & 0.75 & 0.80 & 0.85 & 0.90 \\
\hline
TRACE         & 0\%  & 0\%  & 17\% & 50\% & 50\% & 67\%  & 83\% & 83\% \\
$X$ & 0\%  & 0\%  & 0\% & 33\% & 50\% & 67\%  & 67\% & 83\% \\
$Y$ & 0\%  & 33\% & 50\% & 67\% & 67\% & 83\% & 83\% & 83\% \\
$Z$ & 33\% & 50\% & 67\% & 67\% & 50\% & 67\%  & 67\% & 50\%  \\
\hline
\end{tabular}
\tablecomments{Percentage of populated $15^{\circ}$ wide angular bins ($0^{\circ}$--$90^{\circ}$, folded) for which the correlation crosses below the threshold $C$ within the sampled spacecraft separation range ($\sim$10s--250 km), using 50 km separation slices. $C=0.85$ was adopted as the threshold that best balances coverage across all four quantities.}
\end{table}

Figure 9 presents $L_{\theta}$ at the correlation threshold of $C = 0.85$ plotted as a function of the angle $\theta$. The average correlation lengths of the trace and the components (X,Y,Z) are denoted by: red diamonds, blue circles, yellow squares, and green triangles respectively. Anchored at the $60^{\circ}$ bin and $L_{\theta}=75\ \text{km}$ are a solid black line and dotted black line representing pure 2D turbulence ($1/sin(\theta)$) and pure slab turbulence ($1/cos(\theta)$) respectively. Qualitatively the data seems to follow the pure 2D curve most closely. We also show a dashed horizontal line denoting perfect isotropic turbulent behavior. Correlation lengths at large angles approach this line but deviate significantly from it at small angles, even when accounting for uncertainties.

To better quantitatively assess which geometry better describes the data we independently fit each of the four quantities (Trace, X, Y, and Z) to single parameter models $L_{2D}(\theta) = \frac{A}{\sin(\theta)} \ \text{and}\ L_{Slab}(\theta)=\frac{B}{cos(\theta)}$ via weighted least squares. Both $A$ and $B$ are well defined for any set of positive $L(\theta)$ values and the quality of each fit can be assessed independently through a $R^{2}$ test. Table 4 reports the fitted amplitudes and $R^{2}$ for both models for the four quantities.

\begin{figure}[H]
    \centering
    \includegraphics[width=0.9\linewidth]{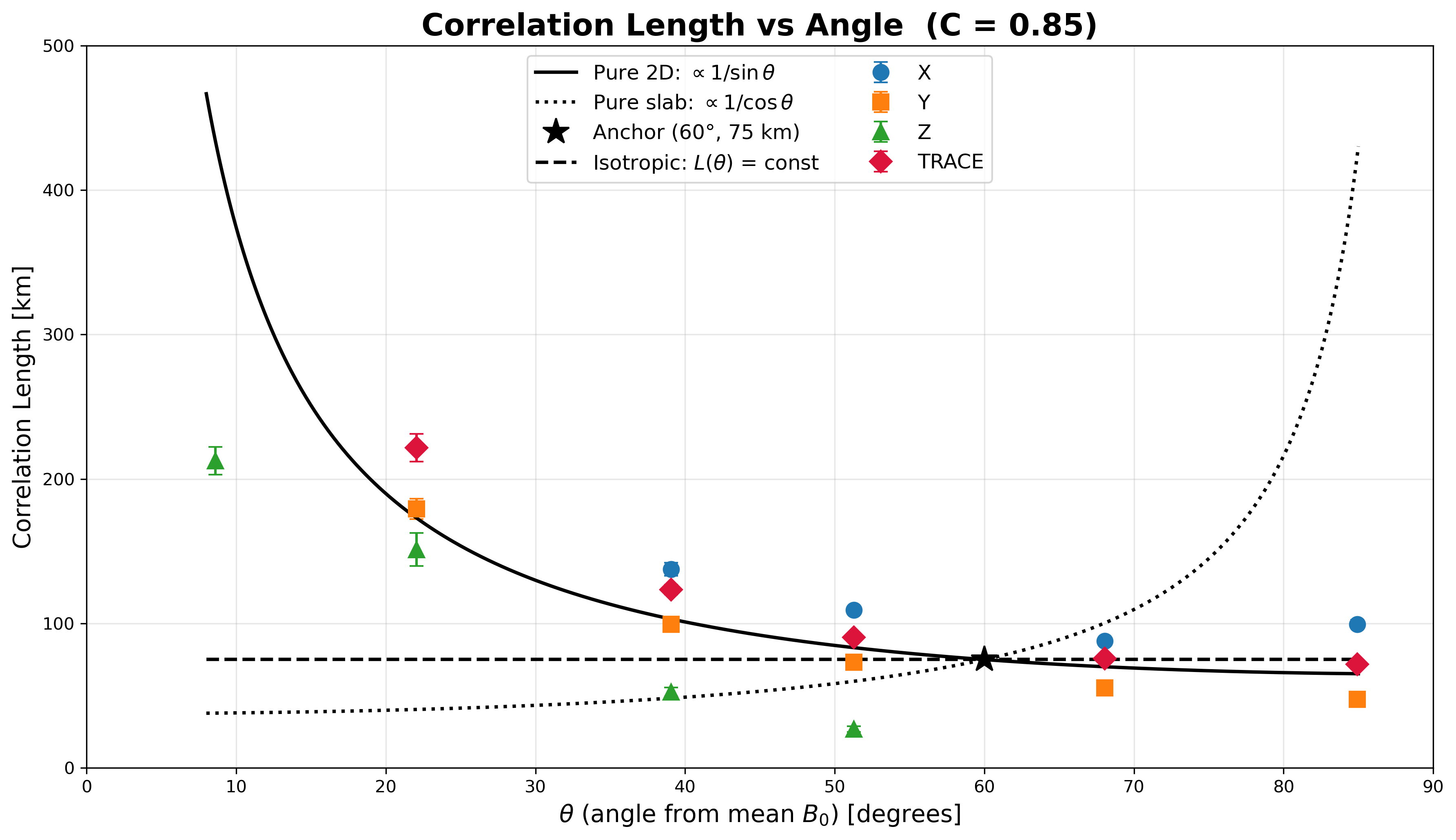}
    \caption{The correlation lengths of the trace and fluctuation components (X,Y,Z) at a chosen correlation length $L(\theta) = 0.85$ are plotted against the angle $\theta$ between  the spacecraft separation vector and the local mean magnetic field. A solid black line representing pure 2D turbulence and a dotted line representing pure slab turbulence are plotted alongside the data. The horizontal dashed line represents the expected behavior of pure isotropic turbulence.}
    \label{fig:placeholder}
\end{figure}

In Table 4, each quantity (Trace, and the X, Y and Z components) not only has a substantially higher $R^{2}_{2D}$ values ($0.784 \leq R^{2}_{2D}\leq0.952$) when compared to $R^2_{Slab}$ ($-23.06 \leq R^{2}_{Slab}\leq -0.229$), but the pure slab fits yield negative $R^2_{Slab}$ values in each case. This provides strong evidence that the observed turbulence is primarily 2D in nature. The fitted 2D amplitudes shown in Table 4 also follow the same ordering in the component contours (Figure 8a-c) with X (the cross-flow transverse component) displaying the longest correlation length, followed by Y (the flow-projected transverse component), and the compressive component Z.

\begin{deluxetable}{lcccccc}[H]
\tablecaption{Pure 2D vs.\ Pure Slab Fits to the Correlation Length \label{tab:2d_slab_fits}}
\tablewidth{0pt}
\tablehead{
\colhead{Quantity} & \colhead{$A$ (2D amp.)} & \colhead{$R^2_{\rm 2D}$} & \colhead{$B$ (slab amp.)} & \colhead{$R^2_{\rm slab}$} & \colhead{Better Fit} \\
\colhead{} & \colhead{(km)} & \colhead{} & \colhead{(km)} & \colhead{} & \colhead{}
}
\startdata
Trace & $72.6 \pm 1.9$  & $0.952$ & $10.7 \pm 6.6$  & $-9.103$ & 2D \\
$X$   & $86.3 \pm 3.3$ & $0.784$ & $13.0 \pm 7.5$ & $-23.060$ & 2D \\
$Y$   & $55.5 \pm 3.5$  & $0.881$  & $5.5 \pm 3.7$  & $-4.023$ & 2D \\
$Z$   & $29.6 \pm 4.6$  & $0.840$  & $25.9 \pm 15.4$  & $-0.229$ & 2D \\
\enddata
\tablecomments{$A$ and $B$ are the independently-fit amplitudes of the pure 2D ($L=A/\sin(\theta)$) and pure slab ($L=B/\cos(\theta)$) models, respectively, via weighted least squares.}
\end{deluxetable}

A complimentary, model independent measure of the spatial structure is the ratio of parallel to perpendicular correlation lengths. Following what was done in a study by \citet{bandyopadhyayGeometryMagneticFluctuations2021}, we measure correlation lengths separately in a field-aligned and field-perpendicular angular wedges using the same angular binning seen in Figures 4 and 7a-c (Parallel: $0^{\circ}-30^{\circ} \ \text{and}\ 150^{\circ}-180^{\circ}$, Perpendicular: $60^{\circ}-120^{\circ}$). Contained within each wedge are the correlations from all the spacecraft pairs which are pooled and binned into 50 km separation slices. There are a total of 1866  measurements in the parallel wedge and 3910 measurements in the perpendicular wedge. The resulting correlation lengths and ratios are displayed in Table 5.

\begin{deluxetable}{lccc}[h]
\tablecaption{Parallel and perpendicular correlation lengths and the resulting
anisotropy ratio at a correlation threshold of $C = 0.85$.\label{tab:aniso}}
\tablehead{
\colhead{Quantity} & \colhead{$\ L_\parallel$ (km)} &
\colhead{$\ L_\perp$ (km)} & \colhead{$\ L_\parallel/\ L_\perp$}}
\startdata
Trace & $>225$          & $73.6 \pm 1.8$ & $>3.1$ \\
$X$   & $>225$          & $93.3 \pm 1.8$ & $>2.4$ \\
$Y$   & $>225$          & $50.8 \pm 1.3$ & $>4.4$ \\
$Z$   & $184.6 \pm 6.8$ & $<25$          & $>7.4$ \\
\enddata
\tablecomments{Lengths are measured in the same
field-aligned ($0^\circ$--$30^\circ$ and $150^\circ$--$180^\circ$) and
field-perpendicular ($60^\circ$--$120^\circ$) separation angular bins used in
Figures 4 and 7a-c, with 50 km separation slices.}
\end{deluxetable}

In the parallel wedge, the average correlations of the magnetic field trace, cross-flow transverse (X), and flow-projected (Y) transverse components remain above the $C=0.85$ threshold, falling to 0.892, 0.904, and 0.856 respectively (Appendix C, Table 6). As a result, their wedge averaged parallel correlation lengths exceed the largest separations where they can be recorded, so we set a lower limit of $L_{\parallel}>225 \ \text{km}$ (the center of the largest separation bin, 200--250 km). This limit reflects the average of the wedge, which is dominated by the most field aligned ($0^{\circ}-15^{\circ}$) separations. Individual bins may cross the threshold where the averaged profile does not (see Appendix D, Table 7). The compressional component (Z) is the only parallel quantity whose mean correlation drops below the threshold with $L_{\parallel}=184.6 \pm 6.8 \ \text{km}$. 

The perpendicular wedge by contrast displays well resolved correlation lengths for the trace and both transverse components ($\text{Trace:}\ 73.6\pm1.8 \ \text{km}, \text{X:} \ 93.3\pm 1.8 \ \text{km},\text{Y:}\ 50.8\pm 1.3 \ \text{km}$). Meanwhile, the compressive component has a correlation length of $L_{\perp}=0.762$ in the smallest spacecraft separation bin (Appendix C, Table 6) and has already passed the threshold. This means that the true correlation length lies below the smallest, measurable perpendicular separation we can resolve $L_{\perp}<25\ \text{km}$ (the center of the smallest separation bin, 0--50 km).

The ratios of $L_{\parallel}$ to $L_{\perp}$ are lower limits, since each quantity had unresolved parallel or perpendicular lengths. All the ratios are greater than one ($>3.1,>2.4,>4.4,>7.4$ for the trace, X, Y, and Z, respectively), indicating that turbulent structures are elongated along the local mean field and narrow across them, as expected in quasi-2D turbulent geometry.

\section{Discussion and Conclusions}

In this study, we characterized the behavior of turbulent fluctuations at ion-kinetic scales using high-resolution data from the MMS spacecraft and a direct, two-point cross-correlation analysis. We found that both the transverse and field-aligned fluctuations exhibit highly anisotropic behavior that is largely dominated by 2D turbulence. Trace correlation values remain just under $\sim0.9$ out to the largest sampled separations ($\sim250 \ \text{km}$) for parallel spacecraft orientations, while dropping down to $\sim0.66$ in perpendicular orientations (Figure 4, Table 2). The anisotropy is reflected in the 2D-contour plot (Figure 5), with contours elongated along $r_{\parallel}$ and compressed along $r_{\perp}$. This was mirrored when we decomposed the fluctuations into their field-aligned components. Parallel spacecraft orientations retained high coherence across $C_{X} \ (\text{cross-flow transverse component}),C_{Y} \ (\text{flow-projected transverse component}), \ \text{and} \ C_{Z} \ (\text{field aligned component})$ (with $C_X$ displaying the largest correlations and $C_{Z}$ showing the lowest) and continued the pattern of decreasing as the orientations shifted to oblique, and then perpendicular alignments (Figure 7a-c). Two-dimensional correlation contours of the mean field-aligned components (Figure 8a-c) exhibited similar behavior to that of the magnetic trace, elongated along the field and narrow across it, and reproduced the same correlation component ordering as Figures 7a-c. Geometrically, our data most closely aligns with a quasi-2D than a slab turbulence structure (Figure 9, Table 4), a conclusion supported by the ratios of parallel to perpendicular correlation lengths (Table 5). This demonstrates that the well-defined quasi-2D structure found at MHD scales \citep{choAnisotropyMagnetohydrodynamicAlfvenic2000a,dassoAnisotropyFastSlow2005,matthaeusAnisotropicThreedimensionalMHD1996a,matthaeusScalingAnisotropyHydromagnetic1998a,oughtonInfluenceMeanMagnetic1994a,shebalinAnisotropyMHDTurbulence1983a,vasquezTHREEDIMENSIONALHYBRIDSIMULATION2014a} persists into the ion-kinetic regime. This differs from studies showing that the dissipation range is more slab-like in nature \citep{Hamilton2008,pineSolarWindTurbulence2020,watsonHighlatitudeObservationsInertialrange2022,watsonHighlatitudeObservationsDissipationrange2024}.

The discrepancy may be attributed to several factors. First, the high cadence resolution and multi-point configuration of the MMS spacecraft, as opposed to single spacecraft observations of ACE used in these prior studies, yield cleaner measurements with reduced aliasing. Second, the single spacecraft determinations of ion-dissipation range anisotropy utilized Taylor's hypothesis which is most uncertain at kinetic scales \citep{huangTestingTaylorFrozeninflow2019a}. Finally, our study incorporates spacecraft separations that approach the electron-inertial range, a regime that was inaccessible in previous studies. This raises the possibility that the predominant turbulent behavior evolves as the cascade transitions from the ion-kinetic to the electron-kinetic scale, which is an interesting direction for future work. We note that the present analysis features a single interval spanning $\sim10$ hours, a longer statistical survey would be required to determine whether quasi-2D dominance found here is typical.

Non-gyrotropic behavior in transverse fluctuations seen in Figures 8 and 9 may be relevant to magnetic helicity dynamics at kinetic scales, which raises an interesting future direction for this work. Because magnetic helicity reflects the organization of fluctuations on a plane orthogonal to the field, the non-gyrotropy we observe could correspond to an anisotropic distribution of helicity at ion-kinetic scales. Such anisotropy may have bearing on the aptly named "helicity barrier". In numerical simulations, the barrier is formed due to the conservation of generalized helicity in imbalanced turbulence. Energy is trapped at perpendicular scales near the ion gyroradius which causes an increase in the turbulent fluctuation amplitudes that approach the ion-inertial length. At this point, fluctuations resemble ion-cyclotron waves with frequencies at approximately the ion-gyrofrequency where wave-particle interactions occur that heat the ions, thus resulting in preferential heating of ions over electrons \citep{meyrandViolationZerothLaw2021,squireElectronIonHeating2023}. 
Although establishing such a connection requires analysis beyond the scope of this study, observational evidence of the helicity barrier is in its infancy \citep{mcintyreEvidenceHelicityBarrier2025a}, making it a prime analysis target for missions such as MMS and future multi-point missions such as HelioSwarm \citep{kleinHelioSwarmMultipointMultiscale2023}.

%% Please use the acknowledgment and contribution environments. This will 
%% be anonomyized when the "anonymous" style option is used. 
\begin{acknowledgments}
This MMS-EPD work supported by MMS Prime Contract NASA499879Q. CWS is supported under UNH subcontract from SwRI under NASA Contract NNG04EB99C and Contract 149961 from JHU/APL in support of the MMS program. BJV is supported under UNH subcontract from SwRI under NASA Contract NNG04EB99C. Data for this research were obtained from the Magnetospheric Multiscale Mission (MMS) via the MMS Science Data Center, managed by the Laboratory for Atmospheric and Space Physics (LASP) \citep{burchMagnetosphericMultiscaleOverview2016a}. Anthropic's Claude (Opus 4.8) assisted with language refinement and code debugging in preparation of this manuscript. All scientific content, analysis, and conclusions are the authors' own.

\end{acknowledgments}

\software{Python-based Space Physics Environment Data Analysis System (PySPEDAS) \citep{grimesSpacePhysicsEnvironment2022}.}


\appendix

\section{Structure Function Comparison}

The second-order structure function quantifies the average mean squared difference between magnetic field fluctuations simultaneously measured at spacecraft 1 and 2 (Equation 3). It is analytically related to the two-point correlation (Equations 5,6), and is used as a consistency check on cross-correlation measurements for each MMS spacecraft pair. Figure 10 shows the results of a comparison between the two-point cross-correlation and second-order structure function. 

The left panel displays a one-to-one comparison of the directly computed cross-correlation function and the correlation derived from the structure function. Each MMS pair is represented by the same colors to those seen in Figures 3 and 6. The dashed line represents a perfect 1:1 agreement in values between both functions. All the points fall along that line, indicating no discrepancies in calculations. The right panel displays the distribution of differences between the two methods. The minute differences (order $10^{-16}$) are consistent with rounding errors rather than an actual deviation between the methods.

\begin{figure}[H]
    \centering
    \includegraphics[width=1\linewidth]{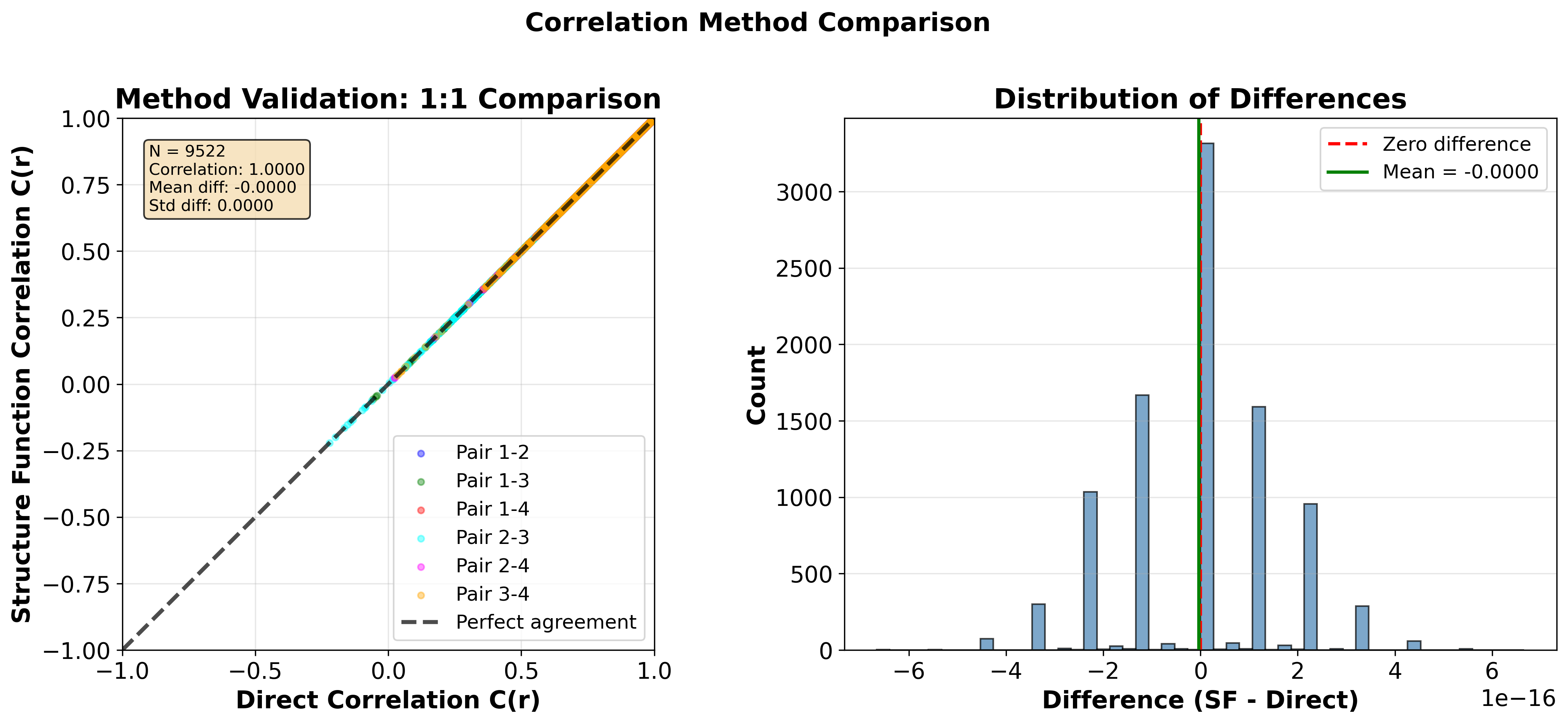}
    \caption{These plots show a comparison of the directly computed normalized two-point correlation and the two-point correlation derived from the second-order structure function. On the left, there is a one-to-one comparison of all 9522 measurements, colored by MMS pair, and a dashed line representing perfect agreement between methods. All of the plotted points fall on that line, marking no discrepancies between the two calculations. The panel on the right presents the complete distribution of differences between the two methods, with the red dashed line marking zero differences and the green line representing the mean. The differences are microscopic, on the order of $10^{-16}$, most likely attributed to rounding, confirming the two calculations are equivalent.}
    \label{fig:placeholder}
\end{figure}

\section{Correlation Length vs Angle (C = 0.75)}

To demonstrate the behavior of selecting a lower correlation threshold, we repeated the analysis found in Figure 9 with the threshold set at $C=0.75$ instead of $C=0.85$. Table 3 tells us that a smaller fraction of angular bins yield a valid threshold crossing at $C=0.75$ and that is evidenced in Figure 11. Data, especially at small angles does not decay past $C=0.75$ and is not plotted. The data points which are present at larger angles does not closely fit to either slab or 2D reference curves. The reduction in coverage, particularly at small angles leaves the fit poorly constrained. This helps to support our choice of adopting a correlation threshold of $C=0.85$ for this study.

\begin{figure}[H]
    \centering
    \includegraphics[width=0.75\linewidth]{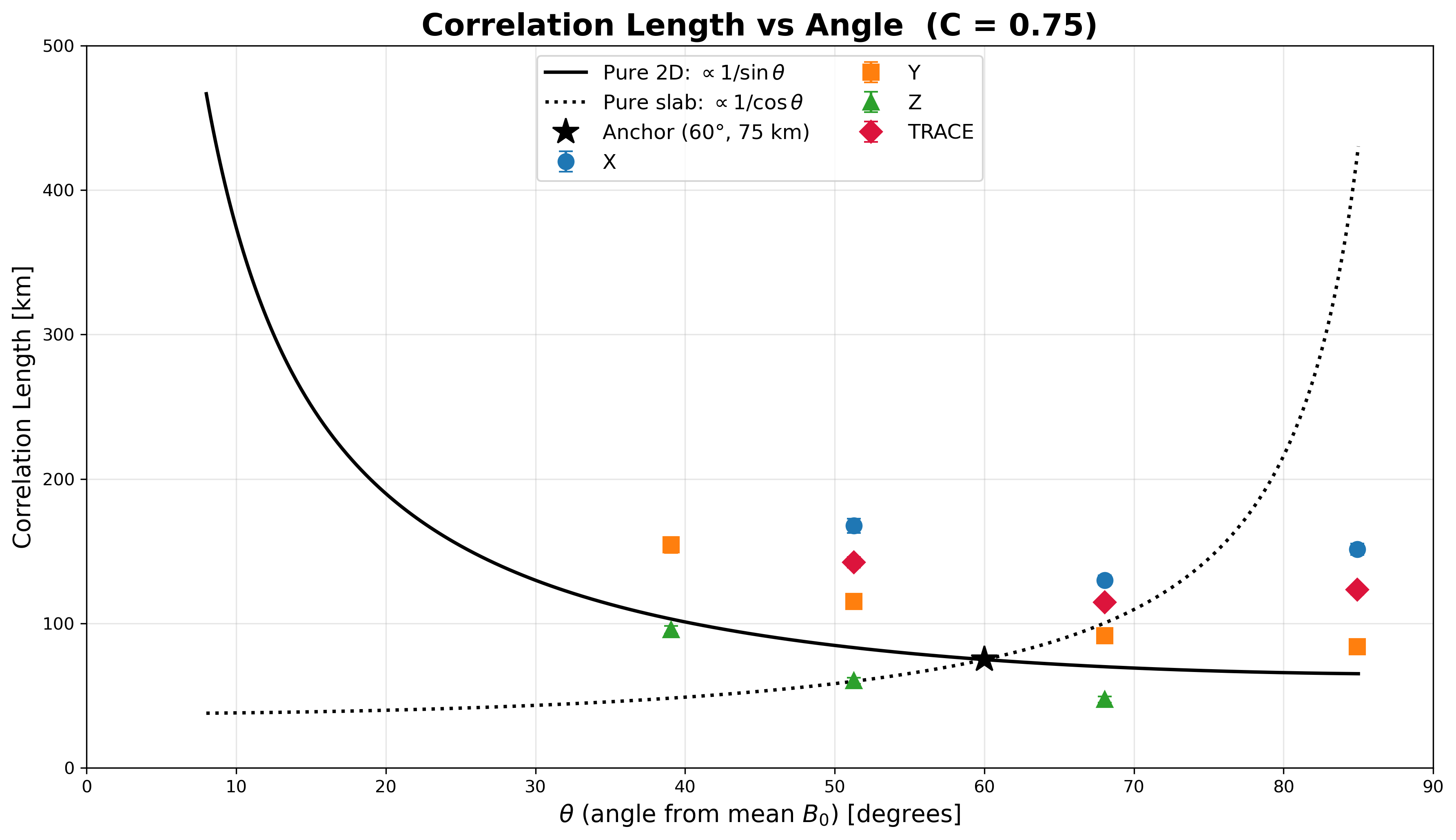}
    \caption{This figure shows the correlation length plotted against the angle $\theta$ when the threshold value is set at C = 0.75 (roughly twice the value of $1/e$) as opposed to C = 0.85 in Figure 9. At this lower threshold, the data does not record any correlation lengths at small angles and is poorly constrained to either slab or 2D reference curves.}
    \label{fig:placeholder}
\end{figure}

%\section{Single Spacecraft Validation at C = 0.85}

%\begin{figure}[H]
    %\centering
    %\includegraphics[width=0.75\linewidth]{Figure Appen 3.png}
    %\caption{
    %This figure shows the correlation length vs the angle $\theta$, similar to Figures 9 and 11. However, it is computed from a single spacecraft (MMS 1) performing an autocorrelation function (ACF) and its second order structure function derived counterpart utilizing Taylor's hypothesis. The different colors denote the different mean field aligned fluctuation components (X: blue, Y: yellow, and Z: green). Data is plotted alongside model fits using the same C = 0.85 threshold and time interval seen in the multi-platform analysis. The single spacecraft analysis shows a similar trend to its multi-spacecraft counterpart, with the dashed line representing the best 2D and slab turbulence mixture was composed of: $90.2\%$ 2D turbulence, and $9.8\%$ slab turbulence from a linear fit.
    %}
    %\label{fig:placeholder}
%\end{figure}

\section{Average Correlation Values versus Spacecraft Separation of Parallel and Perpendicular Wedges}

Table 6 is a detailed breakdown of the average correlation values against the spacecraft separation distances within the parallel and perpendicular wedges used in Table 5. The spacecraft separations are in $50 \ \text{km}$ bins, mirroring the binning in Figures 4 and 7a-c. The number of intervals within each bin, $N$, is displayed followed by the correlation values of the trace and the components (X,Y,Z).

We see that within the parallel wedge, correlations remain above the threshold of $C=0.85$ at the largest separations for the magnetic trace, X and Y, while the correlation values of Z cross the threshold. The inverse is true for the perpendicular wedge, the trace, X, and Y, cross below the $C=0.85$ threshold but $C_{Z}$ starts under the threshold at the smallest separation scales.

\begin{deluxetable}{lccccc}[H]
\tablecaption{The mean correlation values versus spacecraft separation within the field-aligned and
field-perpendicular wedges.}
\tablehead{\colhead{Separation (km)} & \colhead{N} & \colhead{Trace} &
\colhead{$C_{X}$} & \colhead{$C_{Y}$} & \colhead{$C_{Z}$}}
\startdata
\cutinhead{Parallel wedge ($0^\circ$--$30^\circ$ and $150^\circ$--$180^\circ$)}
0--50 km    & 311 & 0.983 & 0.987 & 0.979 & 0.940 \\
50--100 km  & 490 & 0.966 & 0.973 & 0.955 & 0.915 \\
100--150 km & 458 & 0.956 & 0.963 & 0.941 & 0.895 \\
150--200 km & 311 & 0.929 & 0.939 & 0.903 & 0.859 \\
200--250 km & 296 & 0.892 & 0.904 & 0.856 & 0.812 \\
\cutinhead{Perpendicular wedge ($60^\circ$--$120^\circ$)}
0--50 km    &  643 & 0.938 & 0.957 & 0.919 & 0.762 \\
50--100 km  & 1344 & 0.847 & 0.885 & 0.785 & 0.588 \\
100--150 km & 1236 & 0.737 & 0.789 & 0.641 & 0.440 \\
150--200 km &  503 & 0.620 & 0.672 & 0.521 & 0.298 \\
200--250 km &  184 & 0.664 & 0.754 & 0.477 & 0.427 \\
\enddata
\tablecomments{Starting from the left, there are spacecraft separation distances for both the parallel and perpendicular wedges. This is followed by the number of intervals that fall into each ones of the bins, $N$, and the correlation values for the trace, and the components $C_{X}$,$C_{Y}$, and $C_{Z}$. The
parallel correlations remain above $C = 0.85$ across the full sampled range for
the trace and both transverse components, so their parallel correlation lengths
are unresolved. Meanwhile, the compressional component is sampled below the threshold of $C=0.85$ in the smallest perpendicular spacecraft separations.}
\end{deluxetable}

\section{Correlation Lengths per Separation Angle at C = 0.85}

Table 7 is a detailed breakdown of the average correlation lengths as a function of their $15^{\circ}$ angular bins. In Table 5, we average the data within the parallel slice ($0^{\circ}-30^{\circ}$ and $150^{\circ}-180^{\circ}$ folded), to determine the correlation length for each quantity at the threshold, $C=0.85$. Two angular bins that form the wedge contribute unequally. The $0^{\circ}-15^{\circ}$ bin contains 1090 of the 1866 parallel measurements  compared to the  $15^{\circ}-30^{\circ}$ bin which holds the remaining 776 measurements. This results in the average of the parallel wedge remaining above $C=0.85$ for the trace, X, and Y  out to the largest separation bin centered at 225 km. The Z component meanwhile, does cross the threshold at the smallest angles. However, at the largest perpendicular Z has already fallen below $C=0.85$ so its length is unresolved and bound to the smallest separation bin centered at 25 km.

\begin{deluxetable}{lcccccc}[H]
\tablecaption{Average correlation lengths presented as a function of angular binning.}
\tablehead{\colhead{Bin (Degrees)} & \colhead{Average $\theta$} & \colhead{N} & \colhead{Trace (km)} & \colhead{X (km)} & \colhead{Y (km)} &\colhead{Z (km)}}
\startdata
0--15 & 8.6 & 1090 & $>225$ & $>225$ & $>225$ & $212 \pm 9.6$ \\
15--30 & 22.1 & 776 & $221 \pm 9.6$ & $>225$ & $179.4 \pm 7.0$ & $151.1 \pm 11.4$ \\ 
30--45 & 39.1 & 1494 & $123.4 \pm 3.4$ & $137.5 \pm 4.5$ & $99.4 \pm 3.0$ & $52.6 \pm 3.1$ \\
45--60 & 51.3 & 2252 & $90.4 \pm 2$ & $109.2 \pm 2.6$ & $73.1 \pm 2.5$ & $26.8 \pm 2$ \\
60--75 & 68.1 & 1698 & $75.8 \pm 1.8$ & $87.8 \pm 2.1$ & $55.4 \pm 2.1$ & $<25$ \\
75--90 & 84.9 & 2212 & $71.7 \pm 2.6$ & $99.5 \pm 3.0$ & $47.5 \pm 1.7$ & $<25$ \\
\enddata
\tablecomments{The table displays a detailed breakdown of the average correlation lengths found within each $15^{\circ}$ angular bin. The average $\theta$ is shown along with the total number of independent intervals, $N$, within the bin. }
\end{deluxetable}

%% For this sample we use BibTeX plus aasjournalv7.bst to generate the

\bibliography{Citations}{}
\bibliographystyle{aasjournalv7}



\end{document}